\documentclass[a4paper,11pt]{article}
\usepackage{jcappub} 
\usepackage{orcidlink}
\usepackage{makecell}
\usepackage{amsmath}
\usepackage{multirow}
\usepackage{romannum}
\usepackage{booktabs}  
\usepackage{threeparttable}  
\usepackage{adjustbox}

\usepackage{tikz}
\usepackage{placeins}
\graphicspath{{figures/}}
\usetikzlibrary{arrows.meta,positioning,calc}

\title{Forecasting Constraints on Phenomenological Modified Gravity from CSST Multi-Probe Observations}

\author[a, b]{Pengcheng Huang~\orcidlink{0009-0006-8559-0063},}
\author[b]{Anda Chen,}
\author[a,b,c,1]{Yan Gong~\orcidlink{0000-0003-0709-0101},\note{Corresponding author.}}
\author[a]{Haitao Miao~\orcidlink{0000-0003-0850-3641},}
\author[d]{Minglin Wang~\orcidlink{0009-0000-7413-654X},}
\author[a]{Hengjie Lin~\orcidlink{0000-0003-4528-656X},}
\author[a, b, e, f, g]{Xuelei Chen~\orcidlink{0000-0001-6475-8863}.}

\affiliation[a]{National Astronomical Observatories, Chinese Academy of Sciences, Beijing, 100101, China}
\affiliation[b]{School of Astronomy and Space Sciences, University of Chinese Academy of Sciences, Beijing, 100049, China}
\affiliation[c]{Science Center for Chinese Space Station Survey Telescope, National Astronomical Observatories, Chinese Academy of Sciences, Beijing 100101, China}
\affiliation[d]{INAF–Osservatorio Astronomico di Capodimonte, Salita Moiariello 16, I-80131 Napoli, Italy}
\affiliation[e]{Department of Physics, College of Sciences, Northeastern University, Shenyang 110819, China}
\affiliation[f]{Centre for High Energy Physics, Peking University, Beijing 100871, People’s Republic of China}
\affiliation[g]{State Key Laboratory of Radio Astronomy and Technology, China}

\emailAdd{huangpc@bao.ac.cn} 
\emailAdd{gongyan@bao.ac.cn}

\abstract{We forecast constraints on phenomenological modified gravity (MG) from the Chinese Space Station Survey Telescope (CSST) by considering the mock data of photometric $3\times 2\mathrm{pt}$ correlations (cosmic shear, galaxy--galaxy lensing, and galaxy clustering), spectroscopic galaxy clustering, and ultra-deep field (UDF) Type Ia supernovae (SNe Ia).
Without assuming a specific MG theory, we adopt two parameters, $\mu_0$ and $\Sigma_0$, to characterize deviations from general relativity in the Newtonian potential $\Psi$ and the Weyl potential $(\Phi + \Psi)/2$, respectively.
Assuming a \textit{Planck} 2018 fiducial $\Lambda\mathrm{CDM}$ cosmology with $\mu_0 = \Sigma_0 = 0$, we generate the mock data and perform Markov Chain Monte Carlo (MCMC) constraints on the cosmological and nuisance parameters simultaneously.
We find that the $3\times 2\mathrm{pt}$ analysis alone yields $1\sigma$ constraints of $\sigma(\mu_0) \simeq 0.4$ and $\sigma(\Sigma_0) \simeq 0.07$, while spectroscopic clustering + SNe Ia gives $\sigma(\mu_0) \simeq 0.4$.
Combining all above CSST probes can effectively break parameter degeneracies, tightening the joint constraints to $\sigma(\mu_0) \simeq 0.2$ and $\sigma(\Sigma_0) \simeq 0.06$, which improves $\mu_0$ precision by a factor of $\sim 2$ over $3\times 2\mathrm{pt}$ analysis alone or spectroscopic galaxy clustering + SNe Ia. The nuisance parameters, including intrinsic alignments, baryonic feedback, shear calibration, photometric redshift, and galaxy biases, can also be effectively constrained. This indicates that CSST multi-probe observations constitute a powerful tool for testing gravity theories and constraining phenomenological modified gravity models.}

\begin{document}
\maketitle
\flushbottom
\section{Introduction} \label{sec1}

Since the discovery of the accelerated expansion of the Universe in 1998 \citep{Riess1998,Perlmutter1999}, two primary theoretical frameworks have emerged to explain this phenomenon.
The first attributes cosmic acceleration to dark energy---either a cosmological constant $\Lambda$ or a dynamical component with negative pressure---operating within Einstein's general relativity (GR) \citep{Copeland2006}.
The second invokes modified gravity (MG), which alters the laws of gravity on cosmological scales \citep{Joyce2015}.
Numerous MG theories have been proposed, including $f(R)$ gravity \citep{HuSawicki2007}, the Dvali--Gabadadze--Porrati (DGP) braneworld model \citep{Dvali2000}, and general Horndeski scalar--tensor theories \citep{Horndeski1974,Deffayet2011}.
Rather than testing each candidate theory individually, cosmological analyses widely parameterize departures from GR in a model-independent manner using two phenomenological functions, $\mu(a, k)$ and $\Sigma(a, k)$ \citep{BertschingerZukin2008,Pogosian2010}.
In the conformal Newtonian gauge with scalar metric potentials $\Phi$ and $\Psi$, $\mu(a, k)$ and $\Sigma(a, k)$ modify the Poisson and lensing equations for the Newtonian potential $\Psi$ and the Weyl potential $(\Phi + \Psi)/2$, respectively \citep{Amendola2008,Planck2016DEMG}.
Accordingly, $\mu(a, k)$ governs the growth of non-relativistic matter perturbations, while $\Sigma(a, k)$ controls light deflection in gravitational lensing.

Obtaining tight constraints on these MG functions requires probing both cosmic large-scale structure (LSS) and the background expansion history.
On one hand, photometric $3\times 2\mathrm{pt}$ analysis, combining cosmic shear, galaxy--galaxy lensing, and photometric galaxy clustering \citep{KrauseEifler2017,Abbott2023}, measures the shapes and angular positions of vast numbers of galaxies.  Since gravitational lensing directly traces the Weyl potential, $3\times 2\mathrm{pt}$ measurement is particularly sensitive to $\Sigma$, while also carrying sensitivity to $\mu$ through structure growth.
On the other hand, spectroscopic galaxy surveys obtain precise redshifts to map the three-dimensional (3D) galaxy distribution, simultaneously probing geometric distances via baryon acoustic oscillations (BAO) and the Alcock--Paczy\'nski (AP) effect as well as structure growth via redshift-space distortions (RSD) \citep{Kaiser1987}, thereby directly constraining $\mu$ \citep{Simpson2013}.
Meanwhile, Type Ia supernovae (SNe Ia) anchor the late-time distance--redshift relation \citep{Brout2022}, tightly restricting $\Omega_{\mathrm{m}}$ and breaking degeneracies between background cosmology and MG perturbation effects \citep{Planck2016DEMG,Ishak2025}.
Combining these complementary datasets can effectively constrain $\mu$, $\Sigma$, and standard cosmological and systematical parameters, enabling stringent tests of GR \citep{Simpson2013,Joudaki2018,Ishak2025}.

To date, cosmological observations---including \textit{Planck} cosmic microwave background (CMB) data \citep{Planck2016DEMG}, Stage-III galaxy surveys such as the Dark Energy Survey (DES) \citep{Abbott2023} and Kilo-Degree Survey (KiDS) \citep{Joudaki2018,Stolzner2026KiDS}, and the Stage-IV Dark Energy Spectroscopic Instrument (DESI) \citep{Ishak2025}---have placed significant bounds on MG parameters.
Additional ongoing and upcoming Stage-IV surveys and missions---including $Euclid$ \citep{Euclid2025Overview,Euclid2026MG,Euclid2026MGReview}, the Vera C. Rubin Observatory's Legacy Survey of Space and Time (LSST) \citep{Ivezic2019,Fang2022,Leonard2026}, the Nancy Grace Roman Space Telescope (Roman) \citep{Akeson2019,Wenzl2022}, and the Chinese Space Station Survey Telescope (CSST) \citep{Zhan2011,Zhan2021,Gong2019,Gong2025,CSST2026Overview}---will push tests of gravity to unprecedented precision.

For example, CSST is scheduled for launch around 2027, and will conduct a 10-year wide-field ($17{,}500\,\mathrm{deg}^2$) and deep-field ($400\,\mathrm{deg}^2$) survey \citep{CSST2026Overview}, while simultaneously performing nine-band photometric imaging and three-band slitless spectroscopy.
In addition, CSST will perform a $9\,\mathrm{deg}^2$ ultra-deep field (UDF) survey with multi-epoch observations during its first two years, enabling the discovery and monitoring of SNe Ia out to a high redshift ($z \sim 1.3$) \citep{CSST2026Overview,Wang2024,Wang2026SNRNN}.
These synergistic capabilities make CSST a premier facility for precision multi-probe cosmology and tests of gravity.
Extensive forecasts have already demonstrated CSST's strong constraining power on dark energy and standard cosmological parameters \citep{Gong2019,Miao2023,Duan2026PNG,Xiong2025Joint,Jiang2026MeerKAT}, as well as on massive neutrinos \citep{Lin2022}, ultralight axions \citep{Lin2024}, and primordial black holes \citep{Hu2026PBH}.
For modified gravity, previous CSST studies have either focused on specific theories \citep{Chen2022BD,Yan2024fR,Yan2026fR3x2pt} or used the $E_G$ statistic to test gravity \citep{SongZheng2027EG}.
Here, we go beyond model-specific analyses and forecast joint constraints on the present-day MG parameters $(\mu_0, \Sigma_0)$ from mock CSST wide-field photometric $3\times 2\mathrm{pt}$ correlations, spectroscopic galaxy clustering, and UDF SNe~Ia.

The paper is organized as follows.
In Section~\ref{sec2}, we introduce the phenomenological MG framework and the theoretical modeling of each probe.
Section~\ref{sec3} outlines the mock data generation, likelihood formalism, and Markov Chain Monte Carlo (MCMC) parameter-inference.
In Section~\ref{sec4}, we present the constraints from individual and joint probes, and compare them with the results from current  and Stage-IV observations.
We summarize our work in Section~\ref{sec5}.

\section{Theoretical Modeling} \label{sec2}
In this section, we present the theoretical framework for our forecast.
We first introduce the phenomenological MG model in Section~\ref{sec2.1}, and then discuss the observable predictions and systematic effects for photometric $3\times 2\mathrm{pt}$ (Section~\ref{sec2.2}), spectroscopic galaxy clustering (Section~\ref{sec2.3}), and SNe Ia (Section~\ref{sec2.4}).

\subsection{Phenomenological Modified Gravity Model} \label{sec2.1}

In the conformal Newtonian gauge, the spatially flat Friedmann--Lema\^{i}tre--Robertson--Walker (FLRW) metric with scalar perturbations is given by \citep{MaBertschinger1995}
\begin{equation}
    \mathrm{d}s^2 = a^2(\tau) \left[ -(1 + 2\Psi)\,\mathrm{d}\tau^2 + (1 - 2\Phi)\,\mathrm{d}\mathbf{x}^2 \right],
    \label{eq:flrw_metric}
\end{equation}
where $a(\tau)$ is the scale factor, $\tau$ is the conformal time, $\Psi$ is the Newtonian gravitational potential, and $\Phi$ is the spatial curvature perturbation.
In standard GR, when anisotropic stress is negligible, the two metric potentials coincide ($\Phi = \Psi$).
On subhorizon scales, the Fourier-space Poisson and lensing equations in GR take the form
\begin{align}
    -k^2 \Psi_{\mathrm{GR}} &= 4\pi G a^2 \bar{\rho}_{\mathrm{m}} \delta_{\mathrm{m}}, \label{eq:gr_poisson} \\
    -k^2 (\Phi_{\mathrm{GR}} + \Psi_{\mathrm{GR}})/2 &= 4\pi G a^2 \bar{\rho}_{\mathrm{m}} \delta_{\mathrm{m}}, \label{eq:gr_lensing}
\end{align}
where $G$ is Newton's gravitational constant, $k$ is the comoving wavenumber, $\bar{\rho}_{\mathrm{m}}$ is the background matter density, and $\delta_{\mathrm{m}} \equiv \delta \rho_{\mathrm{m}} / \bar{\rho}_{\mathrm{m}}$ is the matter density contrast.

Under the quasi-static approximation, departures from GR are parameterized by the functions $\mu(a, k)$ and $\Sigma(a, k)$, which generalize Equations~\eqref{eq:gr_poisson} and \eqref{eq:gr_lensing} to \citep{Pogosian2010,Planck2016DEMG}
\begin{align}
    -k^2 \Psi &= 4\pi G a^2 \mu(a, k) \bar{\rho}_{\mathrm{m}} \delta_{\mathrm{m}}, \label{eq:modified_poisson} \\
    -k^2 (\Phi + \Psi)/2 &= 4\pi G a^2 \Sigma(a, k) \bar{\rho}_{\mathrm{m}} \delta_{\mathrm{m}}. \label{eq:modified_lensing}
\end{align}

In general, $\mu(a, k)$ and $\Sigma(a, k)$ depend on both cosmic time (via $a$) and spatial scale (via $k$).
However, current cosmological observations only weakly constrain their scale dependence for the functional forms tested \citep[e.g.,][]{Ishak2025}.
We therefore adopt a scale-independent parameterization in our forecast.
Furthermore, because MG is primarily invoked to explain late-time cosmic acceleration, we model departures from GR as proportional to the dark energy density fraction so that they vanish at early times.
We adopt a spatially flat $\Lambda\mathrm{CDM}$ background expansion history with a constant dark energy equation of state, $w(a) = -1$, which is a standard baseline in phenomenological MG analyses \citep[e.g.,][]{Planck2016DEMG,Abbott2023,Ishak2025,Euclid2026MG,Euclid2026MGReview}.
Under this background, we parameterize $\mu(a)$ and $\Sigma(a)$ as \citep{Simpson2013,Ishak2025}
\begin{align}
    \mu(a) &= 1 + \mu_0 \frac{\Omega_{\mathrm{DE}}(a)}{\Omega_{\mathrm{DE},0}}, \label{eq:mu_param} \\
    \Sigma(a) &= 1 + \Sigma_0 \frac{\Omega_{\mathrm{DE}}(a)}{\Omega_{\mathrm{DE},0}}, \label{eq:sigma_param}
\end{align}
where $\Omega_{\mathrm{DE}}(a)$ is the dark energy density fraction at scale factor $a$ and $\Omega_{\mathrm{DE},0}$ is its present-day value ($a = 1$).
The free parameters $\mu_0$ and $\Sigma_0$ quantify the present-day deviations from GR, recovering standard GR when $\mu_0 = \Sigma_0 = 0$.

\begin{figure}[!htbp]
\centering
\includegraphics[width=0.7\columnwidth]{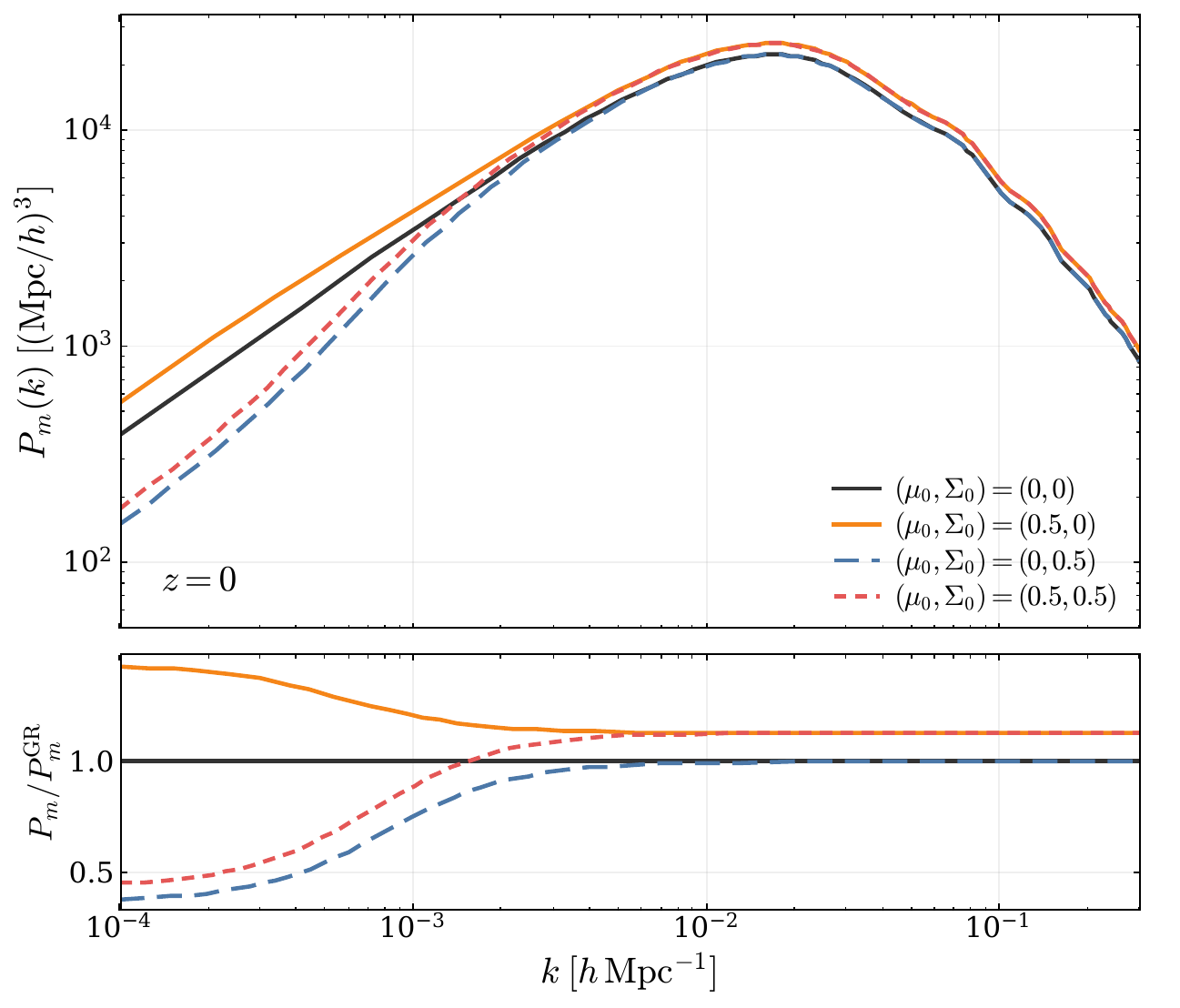}
\caption{Linear matter power spectrum $P_{\mathrm{m}}(k)$ at $z = 0$ for representative values of $(\mu_0, \Sigma_0)$ (upper panel).The lower panel shows the ratio $P_{\mathrm{m}}(k)/P_{\mathrm{m}}^{\mathrm{GR}}(k)$ relative to the fiducial GR prediction ($\mu_0 = \Sigma_0 = 0$).}
\label{fig:matter-power-mg}
\end{figure}

In this analysis, we compute the linear matter power spectrum, together with the linear growth factor $D(z)$ and growth rate $f(z)$, using \texttt{ISiTGR} \citep{Dossett2011,GarciaQuintero2019}, a modified version of \texttt{CAMB} \citep{Lewis2000} that evolves the full relativistic linear perturbation equations.
Figure~\ref{fig:matter-power-mg} shows the resulting linear matter power spectrum at $z = 0$ for representative values of $(\mu_0, \Sigma_0)$.
To account for nonlinear structure growth and baryonic feedback on small scales, we map the \texttt{ISiTGR} linear matter power spectrum to the nonlinear matter power spectrum $P_{\mathrm{m}}(k, z)$ using the built-in \texttt{HMCode-2020} prescription \citep{Mead2021}, with baryonic feedback parameterized by the active galactic nucleus (AGN) feedback temperature $\log_{10}(T_{\mathrm{AGN}}/\mathrm{K})$.
Because nonlinear gravitational collapse and screening mechanisms in modified gravity are model-dependent \citep{Koyama2009}, applying this $\Lambda\mathrm{CDM}$-calibrated nonlinear mapping directly to the modified-gravity linear spectrum serves as a standard phenomenological (unscreened) approximation \citep[e.g.,][]{Euclid2026MG}. Potential small-scale modeling systematics can be mitigated through the scale cuts and baryonic-feedback marginalization as described in Section~\ref{sec3}.

\subsection{Photometric \texorpdfstring{$3\times 2\mathrm{pt}$}{3x2pt} Angular Power Spectra} \label{sec2.2}

Under the Limber approximation \citep{Limber1953,LoVerde2008}, the angular cross-power spectrum between tracers $X, Y \in \{g, \kappa, \mathrm{I}\}$, representing galaxy clustering, cosmic shear, and intrinsic alignments, respectively, in tomographic bins $i$ and $j$ is
\begin{equation}
    C_{XY}^{ij}(\ell) = \int_{0}^{\chi_{\max}} \frac{\mathrm{d}\chi}{\chi^{2}}\, W_X^i(\chi)\,W_Y^j(\chi)P_{\mathrm{m}}\!\left( \frac{\ell+1/2}{\chi},\,z(\chi)\right),
    \label{eq:Cl_limber}
\end{equation}
where $\chi$ is the comoving radial distance, $\chi_{\max}$ is the comoving distance to the survey boundary, $W_X^i(\chi)$ and $W_Y^j(\chi)$ are the radial weight functions, and $P_{\mathrm{m}}(k, z; \mu_0, \Sigma_0)$ is the nonlinear matter power spectrum described in Section~\ref{sec2.1}.
Because the modified Weyl potential in Equation~\eqref{eq:modified_lensing} introduces an explicit factor of $\Sigma\bigl(a(\chi)\bigr)$ into the lensing kernel \citep{Simpson2013}, the three weight functions are \citep{Lin2022}
\begin{align}
    W_{\kappa}^{i}(\chi) &= \frac{3H_0^{2}\Omega_{\mathrm{m}}}{2c^{2}}\, \frac{\chi}{a(\chi)}\, \Sigma\bigl(a(\chi)\bigr) \notag \\
    &\quad \times \int_{\chi}^{\chi_{\max}} \mathrm{d}\chi'\, n^{i}\bigl(z(\chi')\bigr)\, \frac{\mathrm{d}z}{\mathrm{d}\chi'}\, \frac{\chi'-\chi}{\chi'}, \label{eq:W_kappa} \\[4pt]
    W_g^{i}(\chi) &= b^{i}\,n^{i}\bigl(z(\chi)\bigr)\, \frac{\mathrm{d}z}{\mathrm{d}\chi}, \label{eq:W_g} \\[4pt]
    W_{\mathrm{I}}^{i}(\chi) &= F(\chi)\,n^{i}\bigl(z(\chi)\bigr)\, \frac{\mathrm{d}z}{\mathrm{d}\chi}, \label{eq:W_I}
\end{align}
where $H_0$ is the Hubble constant, $\Omega_{\mathrm{m}}$ is the present-day matter density fraction, $c$ is the speed of light, $n^i(z)$ is the normalized true-redshift distribution in the $i$-th tomographic bin, and $\Sigma(a)$ is defined in Equation~\eqref{eq:sigma_param}.

To model astrophysical and observational systematics, we include photometric redshift (photo-$z$) uncertainties, galaxy bias, intrinsic alignments (IAs), multiplicative shear calibration bias, and additive noise terms.
Photo-$z$ performance is characterized following Ref.~\citep{Cao2018}; we parameterize the uncertainties in each bin $i$ by a redshift offset $\Delta z^i$ and a scatter scaling $\sigma_z^i$ \citep{Gong2019}, which modify $n^i(z)$ as detailed in Section~\ref{sec3.1}.
Within each tomographic bin, we assume a constant linear bias $b^i$ relating galaxy overdensities to the underlying matter field \citep{Lin2022}.
For IAs arising from galaxy shape--tidal field correlations, we adopt the nonlinear alignment (NLA) model \citep{Hirata2004,Bridle2007,Krause2017}, in which the IA kernel $F(\chi)$ in Equation~\eqref{eq:W_I} is
\begin{equation}
    F(\chi) = -A_{\mathrm{IA}} C_1 \rho_{\mathrm{crit}} \frac{\Omega_{\mathrm{m}}}{D(\chi)} \left(\frac{1+z(\chi)}{1+z_{\mathrm{piv}}}\right)^{\eta_{\mathrm{IA}}},
    \label{eq:IA}
\end{equation}
where $A_{\mathrm{IA}}$ and $\eta_{\mathrm{IA}}$ are free parameters, $\rho_{\mathrm{crit}}$ is the present-day critical density, and $D(\chi)$ is the modified-gravity linear growth factor normalized to unity at $z=0$.
We fix $C_1 = 5 \times 10^{-14}\,h^{-2}\,M_\odot^{-1}\,\mathrm{Mpc}^3$ and the pivot redshift $z_{\mathrm{piv}} = 0.6$ following Ref.~\citep{Lin2022}.

The observed $3\times 2\mathrm{pt}$ spectra incorporate multiplicative shear calibration factors $(1 + m_i)$ \citep{Krause2017} together with shot noise, shape noise, and additive systematic error \citep{Lin2022}:
\begin{align}
    \widetilde{C}_{gg}^{ij}(\ell) &= C_{gg}^{ij}(\ell) + \delta_{ij}\frac{1}{\bar{n}_g^{i}} + N_g^{\mathrm{add}}, \label{eq:obs_Cgg} \\[4pt]
    \widetilde{C}_{\kappa\kappa}^{ij}(\ell) &= (1+m_i)(1+m_j) \Bigl[ C_{\kappa\kappa}^{ij}(\ell) + C_{\mathrm{II}}^{ij}(\ell) \notag \\
    &\qquad + C_{\kappa\mathrm{I}}^{ij}(\ell) + C_{\mathrm{I}\kappa}^{ij}(\ell) \Bigr] + \delta_{ij}\frac{\sigma_{\gamma}^{2}}{\bar{n}_g^{i}} + N_{\kappa}^{\mathrm{add}}, \label{eq:obs_Ckk} \\[4pt]
    \widetilde{C}_{g\kappa}^{ij}(\ell) &= (1+m_j) \Bigl[ C_{g\kappa}^{ij}(\ell) + C_{g\mathrm{I}}^{ij}(\ell) \Bigr], \label{eq:obs_Cgk}
\end{align}
where $\delta_{ij}$ is the Kronecker delta (shot and shape noise contribute only to auto-spectra), $\bar{n}_g^i$ is the mean galaxy surface number density in bin $i$, $\sigma_\gamma$ is the per-component intrinsic ellipticity dispersion, and $N_g^{\mathrm{add}}$ and $N_{\kappa}^{\mathrm{add}}$ are additive noises.
We consider 18 photometric nuisance parameters ($\Delta z^i$, $\sigma_z^i$, $b^i$, $A_{\mathrm{IA}}$, $\eta_{\mathrm{IA}}$, and $m_i$) in our likelihood analysis while holding the noise terms fixed.
The fiducial values for the CSST photometric survey---including $b^i$, $\sigma_\gamma^2$, $N_g^{\mathrm{add}}$, and $N_{\kappa}^{\mathrm{add}}$---are specified in Section~\ref{sec3.1}.

\subsection{Spectroscopic Galaxy Clustering} \label{sec2.3}

We model the three-dimensional redshift-space galaxy power spectrum in the $a$-th redshift bin (at effective redshift $z_a$) through its Legendre multipoles $\ell \in \{0, 2, 4\}$ \citep{Gong2019}.
Incorporating the AP effect \citep{Alcock1979,Ballinger1996}, the multipole power spectra are
\begin{equation}
    P_{\ell}^{g,a}(k) = \frac{2\ell + 1}{2\alpha_{\perp}^2 \alpha_{\parallel}} \int_{-1}^{1} \mathrm{d}\mu_k \, P_g^{(s),a}(k', \mu'_k)\, \mathcal{L}_{\ell}(\mu_k),
    \label{eq:spec_multipole}
\end{equation}
where $\mu_k = k_{\parallel}/k$ is the cosine of the angle between the wavevector $\mathbf{k}$ and the line of sight, $\mathcal{L}_{\ell}(\mu_k)$ is the Legendre polynomial of order $\ell$, $D_{\mathrm{A}}(z_a)$ is the angular diameter distance, $H(z_a)$ is the Hubble parameter, and $\alpha_{\perp} = D_{\mathrm{A}}(z_a)/D_{\mathrm{A}}^{\mathrm{fid}}(z_a)$ and $\alpha_{\parallel} = H^{\mathrm{fid}}(z_a)/H(z_a)$ are the AP scaling factors in the transverse and radial directions, with ``fid'' denoting the fiducial cosmology.
The rescaled wavenumber and direction cosine are $k' = \sqrt{(k'_{\parallel})^2 + (k'_{\perp})^2}$ and $\mu'_k = k'_{\parallel} / k'$, where $k'_{\parallel} = k_{\parallel} / \alpha_{\parallel}$ and $k'_{\perp} = k_{\perp} / \alpha_{\perp}$, with $k_{\parallel} = k\mu_k$ and $k_{\perp} = k\sqrt{1 - \mu_k^2}$.

The redshift-space power spectrum $P_g^{(s),a}$ is modeled using the linear Kaiser factor \citep{Kaiser1987} combined with the nonlinear matter power spectrum and a small-scale damping term:
\begin{equation}
    P_g^{(s),a}(k', \mu'_k) = \left[ b_{\mathrm{spec},a} + f(z_a)(\mu'_k)^2 \right]^2 P_{\mathrm{m}}(k', z_a)\, \mathcal{D}(k', \mu'_k),
    \label{eq:spec_kaiser}
\end{equation}
where $b_{\mathrm{spec},a}$ is the linear galaxy bias in the $a$-th spectroscopic bin, $f(z) = \mathrm{d}\ln D(a)/\mathrm{d}\ln a$ is the modified-gravity linear growth rate from \texttt{ISiTGR}, and $P_{\mathrm{m}}(k', z_a)$ is the nonlinear matter power spectrum from \texttt{HMCode-2020}, which also incorporates BAO features.
To capture the fingers-of-God suppression from small-scale peculiar velocities and the line-of-sight smearing from spectroscopic redshift errors \citep{Jackson1972,Peacock1994}, we adopt a Gaussian damping kernel \citep{Gong2019}:
\begin{equation}
    \mathcal{D}(k', \mu'_k) = \exp\!\left[ -(k' \mu'_k \sigma_D)^2 \right],
    \label{eq:spec_fog}
\end{equation}
where $\sigma_D^2 = \sigma_v^2 + \sigma_R^2$, with the intrinsic velocity dispersion $\sigma_v = \sigma_{v0}/(1+z_a)$ and the redshift-error smearing scale $\sigma_R = c(1+z_a)\sigma_{z0}/H(z_a)$.
We also incorporate the Poisson shot noise $1/\bar{n}_g^a$ and systematic noise $N_{\mathrm{sys}}^{g,a}$ \citep{Gong2019,Miao2023}, where $\bar{n}_g^a$ denotes the effective comoving galaxy number density in the $a$-th redshift bin.
The CSST spectroscopic survey specifications---including $\sigma_{v0}$, $\sigma_{z0}$, $N_{\mathrm{sys}}^{g,a}$, and the fiducial biases $b_{\mathrm{spec},a}$---are given in Section~\ref{sec3.2} for generating the mock data.

\subsection{Type Ia Supernovae} \label{sec2.4}
SNe Ia probe the background expansion through the redshift dependence of their standardized apparent magnitudes \citep{Brout2022}.
For a $B$-band absolute magnitude $M_B$, the predicted apparent magnitude at redshift $z$ is
\begin{equation}
    m_{B,\mathrm{th}}(z) = M_B + \mu_{\mathrm{SN}}(z) = M_B + 5\log_{10}\!\left[\frac{d_L(z)}{\mathrm{Mpc}}\right] + 25,
    \label{eq:sn_mag}
\end{equation}
where $\mu_{\mathrm{SN}}(z)$ is the distance modulus.
In the spatially flat background adopted here, the luminosity distance is
\begin{equation}
    d_L(z) = (1 + z) \int_0^z \frac{c\,\mathrm{d}z'}{H(z')}.
    \label{eq:sn_dL}
\end{equation}
We evaluate this distance using the same background expansion history as for the galaxy clustering and weak lensing predictions.

Without an external calibration of $M_B$, the absolute magnitude $M_B$ is completely degenerate with the overall distance scale (and hence $H_0$), entering only through a common magnitude zero point \citep{Brout2022}.
We therefore fit a single zero point across all redshift bins at each likelihood evaluation (see Section~\ref{sec3.4} for details).
For our fixed covariance, this yields the same cosmological likelihood, up to a constant normalization, as analytically marginalizing over $M_B$ with a flat prior \citep{Goliath2001,Conley2011}, so $M_B$ does not appear as an explicit free parameter in our MCMC sampling.
The SN~Ia Hubble diagram thus constrains the shape of the distance--redshift relation, which in our flat $\Lambda\mathrm{CDM}$ background \citep[e.g.,][]{Planck2016DEMG} is primarily sensitive to $\Omega_{\mathrm{m}}$.
Assuming standard astrophysical screening keeps the intrinsic SN~Ia luminosity ($M_B$) redshift-independent, $\mu_0$ and $\Sigma_0$ enter only the perturbation equations, so SNe Ia constrain them indirectly by restricting the range of $\Omega_{\mathrm{m}}$ allowed in the joint analysis \citep[e.g.,][]{Abbott2023,Ishak2025}.

\section{Mock Data} \label{sec3}
In this section, we describe the survey specifications and mock data generation for the photometric $3\times 2\mathrm{pt}$ survey (Section~\ref{sec3.1}), spectroscopic galaxy clustering (Section~\ref{sec3.2}), and UDF SNe Ia (Section~\ref{sec3.3}), followed by the likelihood framework and MCMC analysis setup in Section~\ref{sec3.4}.

\subsection{Photometric \texorpdfstring{$3\times 2\mathrm{pt}$}{3x2pt} Mock Data} \label{sec3.1}

\begin{figure}[!t]
\centering
\includegraphics[width=\columnwidth]{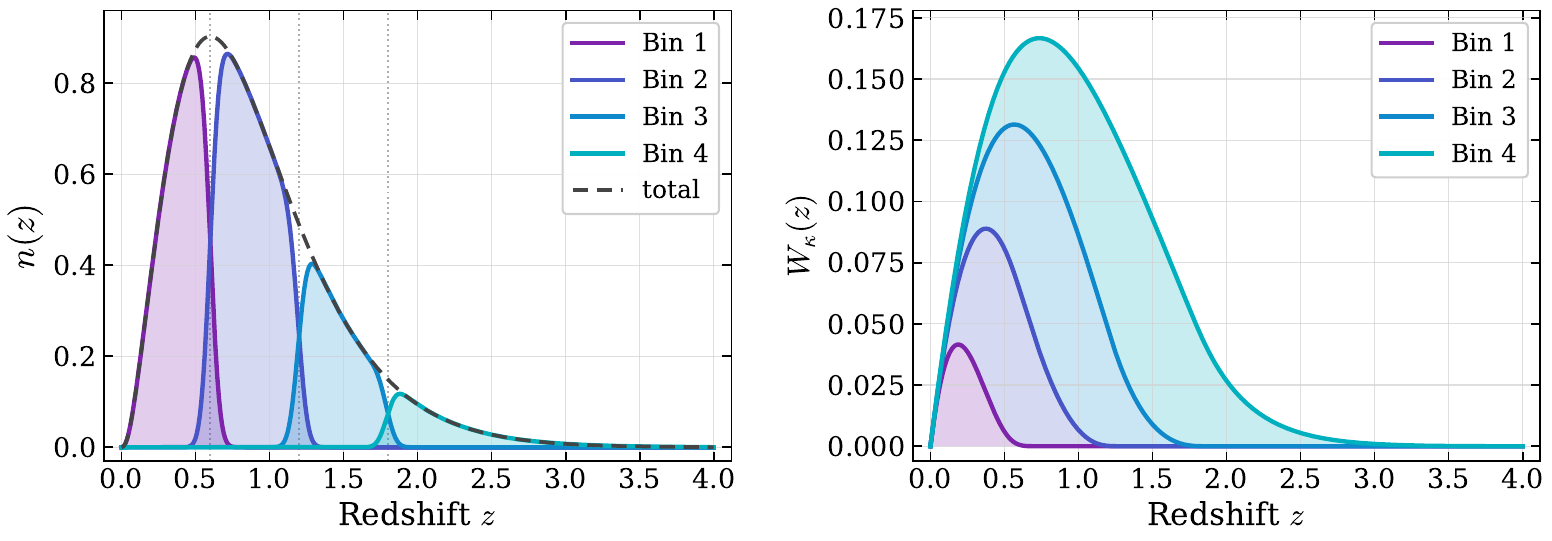}
\caption{The galaxy redshift distributions $n^i(z)$ (left panel) and corresponding weak-lensing weight functions $W_\kappa^i(z)$ (right panel) for the four CSST photometric tomographic bins, computed with fiducial photo-$z$ parameters $\Delta z^i = 0$ and $\sigma_z^i = 0.05$.}
\label{fig:photo_nz_lensing_kernel}
\end{figure}

For the CSST wide-field imaging survey, we adopt a sky fraction of $f_{\mathrm{sky}} \simeq 0.42$ \citep{Miao2023}.
Its nine-band photometric system (${NUV}$, $u$, $g$, $r$, $i$, $z$, ${WV}$, ${WI}$, and $v$) spans $250\text{--}1000\,\mathrm{nm}$, with $5\sigma$ point-source magnitude limits of $25.4$, $25.4$, $26.3$, $26.0$, $25.9$, $25.2$, $26.7$, $26.3$, and $23.2\,\mathrm{AB\,mag}$ \citep{Gong2019,CSST2026Overview}.

Based on these depth specifications, we approximate the COSMOS-based CSST galaxy redshift distribution \citep{Cao2018} using the analytic form adopted in Ref.~\citep{Gong2019,CSST2026Overview}:
\begin{equation}
    n(z) \propto z^2 \exp\!\left(-\frac{z}{z_0}\right),
    \label{eq:nz_distribution}
\end{equation}
with $z_0 = 0.3$, corresponding to a peak redshift of $z_{\mathrm{peak}} = 2z_0 = 0.6$.
We use a single galaxy sample for both lenses and sources, dividing it into four tomographic photo-$z$ bins: $(0, 0.6)$, $(0.6, 1.2)$, $(1.2, 1.8)$, and $(1.8, 4.0)$.
Following Ref.~\citep{Gong2019}, we obtain the redshift distribution in the $i$-th tomographic bin by integrating $n(z)$ weighted by the photo-$z$ error kernel $p^i(z_{\mathrm{p}} \mid z)$ over the photometric bin boundaries $[z_{\mathrm{p,l}}^i,\, z_{\mathrm{p,u}}^i]$,
\begin{equation}
    n^i(z) \propto \int_{z_{\mathrm{p,l}}^i}^{z_{\mathrm{p,u}}^i} \mathrm{d}z_{\mathrm{p}}\, n(z)\, p^i(z_{\mathrm{p}} \mid z),
    \label{eq:nz_bin}
\end{equation}
normalized such that $\int n^i(z)\,\mathrm{d}z = 1$.
We model $p^i(z_{\mathrm{p}} \mid z)$ as a Gaussian distribution,
\begin{equation}
    p^i(z_{\mathrm{p}} \mid z) = \frac{1}{\sqrt{2\pi}\,\sigma_z^i} \exp\!\left[ -\frac{(z - z_{\mathrm{p}} - \Delta z^i)^2}{2(\sigma_z^i)^2} \right],
    \label{eq:photoz_distribution}
\end{equation}
with fiducial photo-$z$ shift $\Delta z^i = 0$ and constant fiducial scatter $\sigma_{z,\mathrm{fid}} = 0.05$. In the MCMC analysis, we sample $\Delta z^i$ and the scatter scaling ratio $\sigma_z^i / \sigma_{z,\mathrm{fid}}$ independently for each bin.
The total galaxy surface number density is $\sim 28\,\mathrm{arcmin}^{-2}$, distributed across the four bins with mean densities of $\bar{n}_g^i = 7.9,\, 11.5,\, 4.6$, and $3.7\,\mathrm{arcmin}^{-2}$ \citep{Gong2019}.
Figure~\ref{fig:photo_nz_lensing_kernel} shows the resulting normalized redshift distributions $n^i(z)$ and weak-lensing weight functions $W_\kappa^i(z)$.

\begin{figure}[!htb]
\centering
\includegraphics[width=0.6\columnwidth]{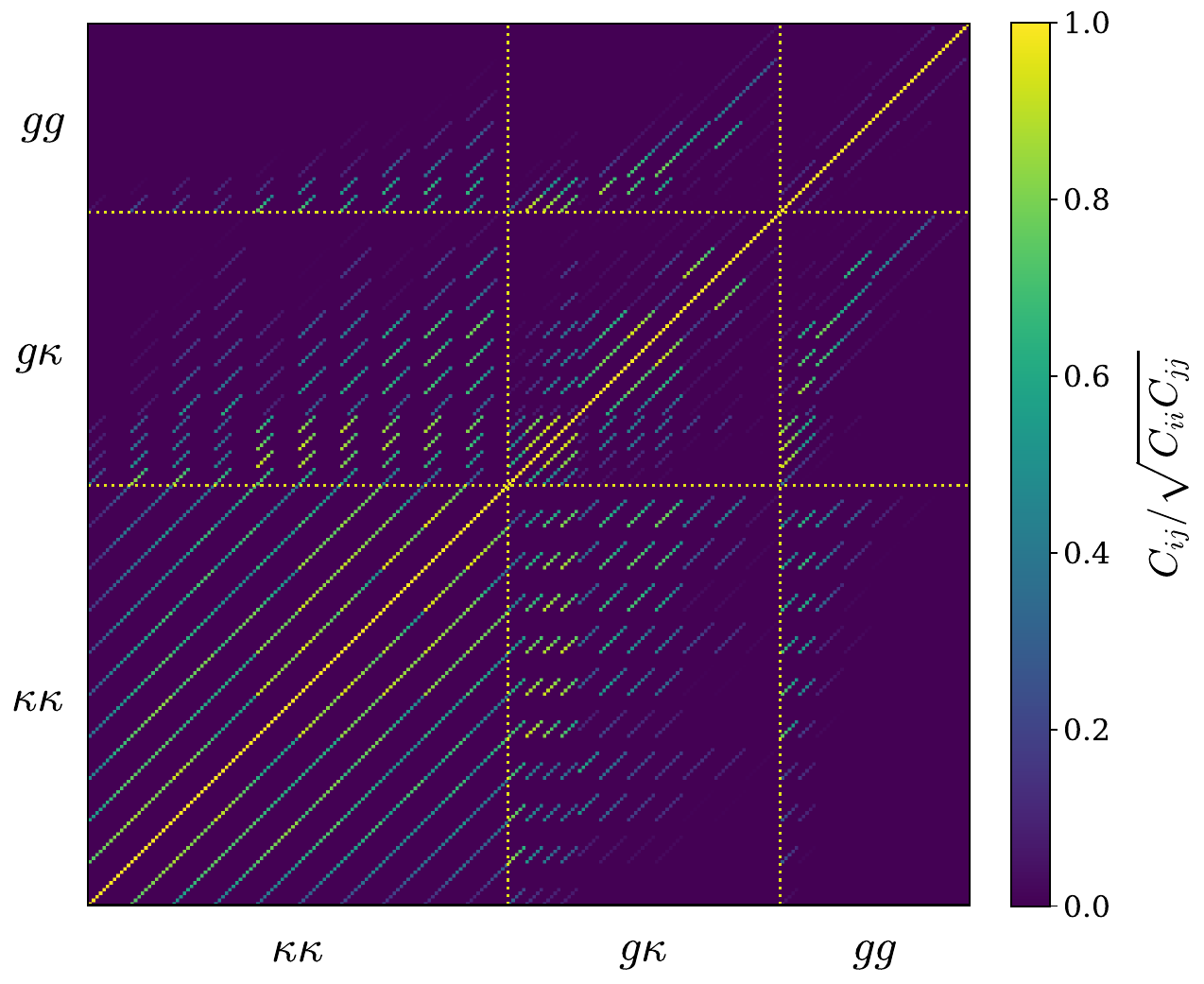}
\caption{Correlation matrix of the photometric $3\times 2\mathrm{pt}$ data vector, obtained by normalizing the covariance matrix as $R_{ij}=\mathrm{Cov}_{ij}/\sqrt{\mathrm{Cov}_{ii}\mathrm{Cov}_{jj}}$. The blocks correspond to cosmic shear ($\kappa\kappa$), galaxy--galaxy lensing ($g\kappa$), and photometric galaxy clustering ($gg$); dotted lines separate the three probe blocks. The color scale gives the correlation coefficient.}
\label{fig:3x2pt-correlation}
\end{figure}

We adopt fiducial linear galaxy biases $b^i = 1 + 0.84\,z_{\mathrm{cen}}^i$ at each bin midpoint $z_{\mathrm{cen}}^i$ \citep{Weinberg2004,Zhan2006}, a per-component ellipticity variance $\sigma_\gamma^2 = 0.04$ \citep{Lin2022}, and additive noise floors $N_g^{\mathrm{add}} = 10^{-8}$ and $N_\kappa^{\mathrm{add}} = 10^{-9}$ \citep{Miao2023}.
We define 20 logarithmically spaced multipole bins over $5 \le \ell \le 3000$, retaining $\ell \ge 50$ to limit Limber-approximation errors on large scales \citep{Lin2022}.
For $gg$ and $g\kappa$, we further impose a nonlinear cutoff $k_{\max} = 0.3\,\mathrm{Mpc}^{-1}$ ($\ell_{\max} \simeq k_{\max}\chi(z_{\mathrm{cen}}^i) \approx 368,\, 935,\, 1331,\, 1900$) and exclude $g\kappa$ bandpowers with fiducial $\mathrm{S/N} < 1$, yielding 254 data points (54 for $gg$, 120 for $\kappa\kappa$, and 80 for $g\kappa$).

We compute the $3\times 2\mathrm{pt}$ covariance matrix at the fiducial cosmology under the Gaussian approximation \citep{Hu2004,Miao2023}, neglecting non-Gaussian and super-sample contributions, which is given by
\begin{equation}
\begin{aligned}
&\operatorname{Cov}\bigl[
  \widetilde{C}_{xy}^{ab}(\ell),\, \widetilde{C}_{mn}^{ij}(\ell')
\bigr] \\
&= \frac{\delta_{\ell\ell'}}{(2\ell+1)f_{\mathrm{sky}}\Delta\ell}
\bigl[
  \widetilde{C}_{xm}^{ai}(\ell)\widetilde{C}_{yn}^{bj}(\ell)
  + \widetilde{C}_{xn}^{aj}(\ell)\widetilde{C}_{ym}^{bi}(\ell)
\bigr],
\end{aligned}
\label{eq:3x2pt_cov}
\end{equation}
where $\Delta\ell$ is the multipole bin width, $a, b, i, j \in \{1, 2, 3, 4\}$ label the tomographic bins, and $x, y, m, n \in \{g, \kappa\}$ denote galaxy clustering or cosmic shear.
Figure~\ref{fig:3x2pt-correlation} displays the correlation matrix of the 254-element $3\times 2\mathrm{pt}$ data vector.
To generate the mock data vector, we perform a Cholesky decomposition of the covariance matrix, $\mathbf{C}_{3\times 2\mathrm{pt}} = \mathbf{L}\mathbf{L}^{\mathsf{T}}$, multiply $\mathbf{L}$ by a standard normal random vector, and add the drawn Gaussian noise realization to the fiducial theoretical spectra.
The resulting mock $\kappa\kappa$, $gg$, and $g\kappa$ angular power spectra are presented in Figures~\ref{fig:mock-shear}, \ref{fig:mock-gg}, and \ref{fig:mock-ggl}, respectively, in Appendix~\ref{app:mock-spectra}.

\subsection{Spectroscopic Galaxy Clustering Mock Data} \label{sec3.2}

The CSST slitless spectroscopic survey covers a wide-field footprint of $17{,}500\,\mathrm{deg}^2$ ($f_{\mathrm{sky}} \simeq 0.42$) \citep{Gong2019}.
It operates across three bands ($GU$, ${GV}$, and ${GI}$) with spectral resolution $R \gtrsim 200$, reaching $5\sigma$ point-source limiting magnitudes of $22\,\mathrm{AB\,mag}$ in ${GU}$ and $23\,\mathrm{AB\,mag}$ in ${GV}$ and ${GI}$.

\begin{figure}[!htbp]
\centering
\includegraphics[width=0.55\columnwidth]{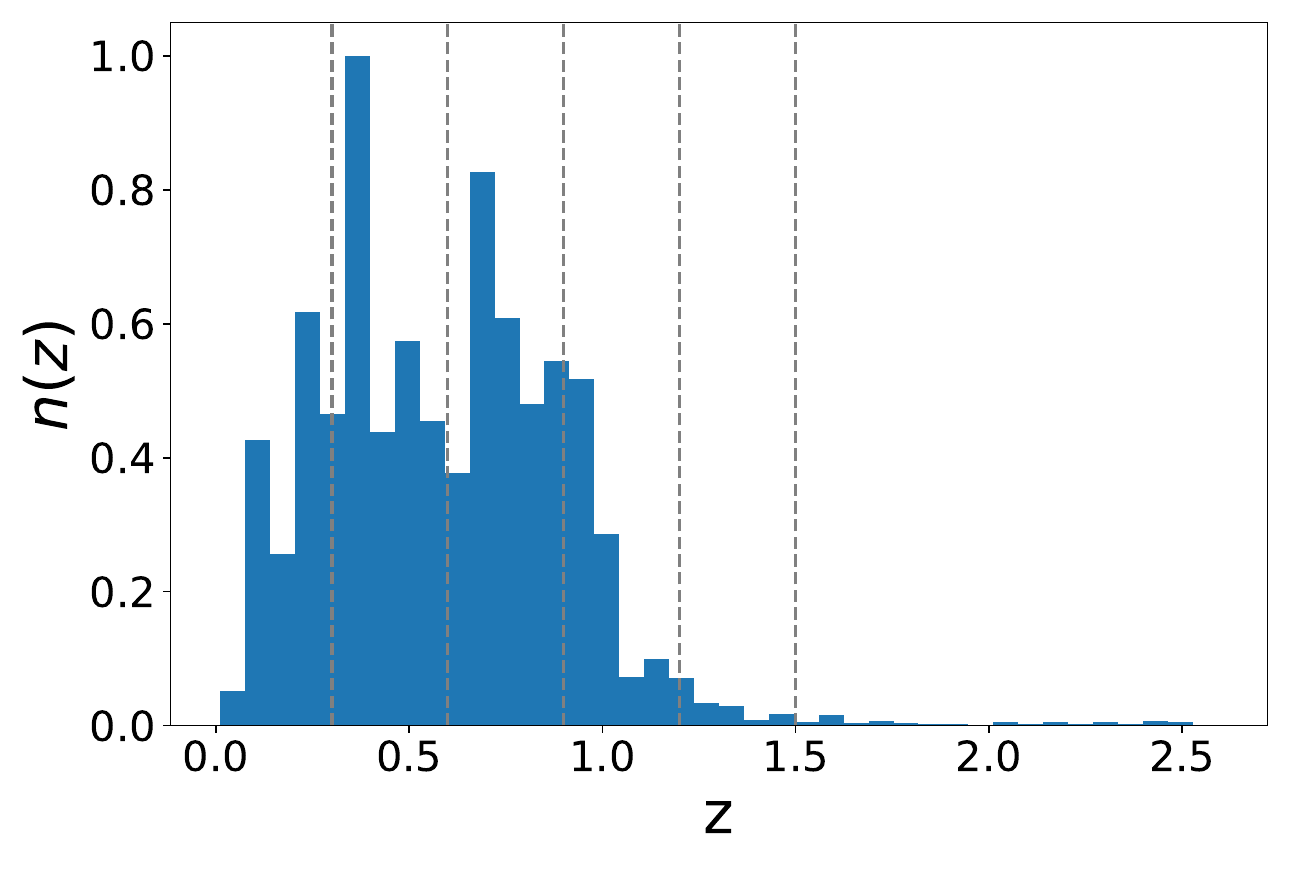}
\caption{Spectroscopic galaxy redshift distribution, normalized to its peak. Dashed vertical lines mark the bounds of the five redshift bins.}
\label{fig:spec-z}
\end{figure}

We divide the redshift range $0 \le z \le 1.5$ into five uniform bins of width $\Delta z = 0.3$ centered at $z_a = 0.15,\, 0.45,\, 0.75,\, 1.05$, and $1.35$; the spectroscopic galaxy redshift distribution and bin boundaries are shown in Figure~\ref{fig:spec-z}.
Following Ref.~\citep{Miao2023}, we adopt zCOSMOS-derived effective comoving galaxy number densities \citep{Lilly2009} of $\bar{n}_g^a = 2.81 \times 10^{-2},\, 1.16 \times 10^{-2},\, 5.63 \times 10^{-3},\, 1.15 \times 10^{-3}$, and $9.65 \times 10^{-5}\,h^3\,\mathrm{Mpc}^{-3}$ across the five bins.
Theoretical predictions in each bin are evaluated at $z_a$, with fiducial linear galaxy biases $b_{\mathrm{spec},a}^{\mathrm{fid}} = 1 + 0.84\,z_a$ \citep{Zhan2006,Miao2023}.
For the small-scale damping and systematic noise floor, we adopt $\sigma_{v0} = 7\,h^{-1}\,\mathrm{Mpc}$, $\sigma_{z0} = 0.002$, and $N_{\mathrm{sys}}^{g,a} = 5.0 \times 10^4\,h_{\mathrm{fid}}^{-3}\,\mathrm{Mpc}^3$ across all bins \citep{Gong2019,Miao2023}.

For the spectroscopic data vector, we retain the full-shape multipoles $\ell \in \{0, 2, 4\}$ across 20 logarithmically spaced wavenumber shells spanning $0.008 \le k \le 0.20\,h\,\mathrm{Mpc}^{-1}$ (300 data points in total), evaluated as $k^2$-weighted shell averages.
Following Ref.~\citep{Grieb2016}, we compute the analytical Gaussian covariance matrix at the fiducial cosmology and hold it fixed during parameter inference, keeping the $\ell, \ell' \in \{0, 2, 4\}$ cross-covariances within each wavenumber shell while treating distinct redshift bins and shells as independent:
\begin{equation}
\begin{aligned}
    C_{\ell\ell'}^{a}(k_i, k_j)
    &= \delta_{ij}\,\frac{(2\ell+1)(2\ell'+1)}{N_{ai}} \\
    &\quad \times \left\langle \int_{-1}^{1} \mathrm{d}\mu_k\, \mathcal{L}_{\ell}(\mu_k)\mathcal{L}_{\ell'}(\mu_k)\, \left[P_g^{(s),a}(k, \mu_k) + \frac{1}{\bar{n}_g^a} + N_{\mathrm{sys}}^{g,a}\right]^2 \right\rangle_{\!i},
\end{aligned}
\label{eq:spec_cov}
\end{equation}
where $P_g^{(s),a}(k, \mu_k)$ is evaluated at the fiducial cosmology, $N_{ai} = V_{s,a} V_{k_i}/(2\pi^2)$ is the number of modes in the $i$-th wavenumber shell $[k_{i,\min}, k_{i,\max}]$ with $V_{k_i} = \int_{k_{i,\min}}^{k_{i,\max}} k^2\,\mathrm{d}k$, $\langle X(k)\rangle_i \equiv V_{k_i}^{-1} \int_{k_{i,\min}}^{k_{i,\max}} k^2 X(k)\,\mathrm{d}k$ denotes the $k^2$-weighted shell average, $V_{s,a}$ is the comoving survey volume in bin $a$ computed under the fiducial cosmology \citep{Miao2024BAO}.

To generate the mock data, we perform a Cholesky decomposition of each $3\times 3$ covariance block and add a correlated Gaussian noise realization to the fiducial theoretical multipoles.
The resulting mock spectroscopic power-spectrum multipoles are shown in Figure~\ref{fig:mock-spec} in Appendix~\ref{app:mock-spectra}.

\subsection{Type Ia Supernovae Mock Data} \label{sec3.3}

In addition to its wide and deep surveys, CSST will conduct its $9\,\mathrm{deg}^2$ UDF survey during its first two years of operation with 250 exposures and 60 s for each, repeatedly visiting each field about 12 times to discover and monitor high-redshift SNe Ia.

\begin{figure}[!htbp]
\centering
\includegraphics[width=0.6\columnwidth]{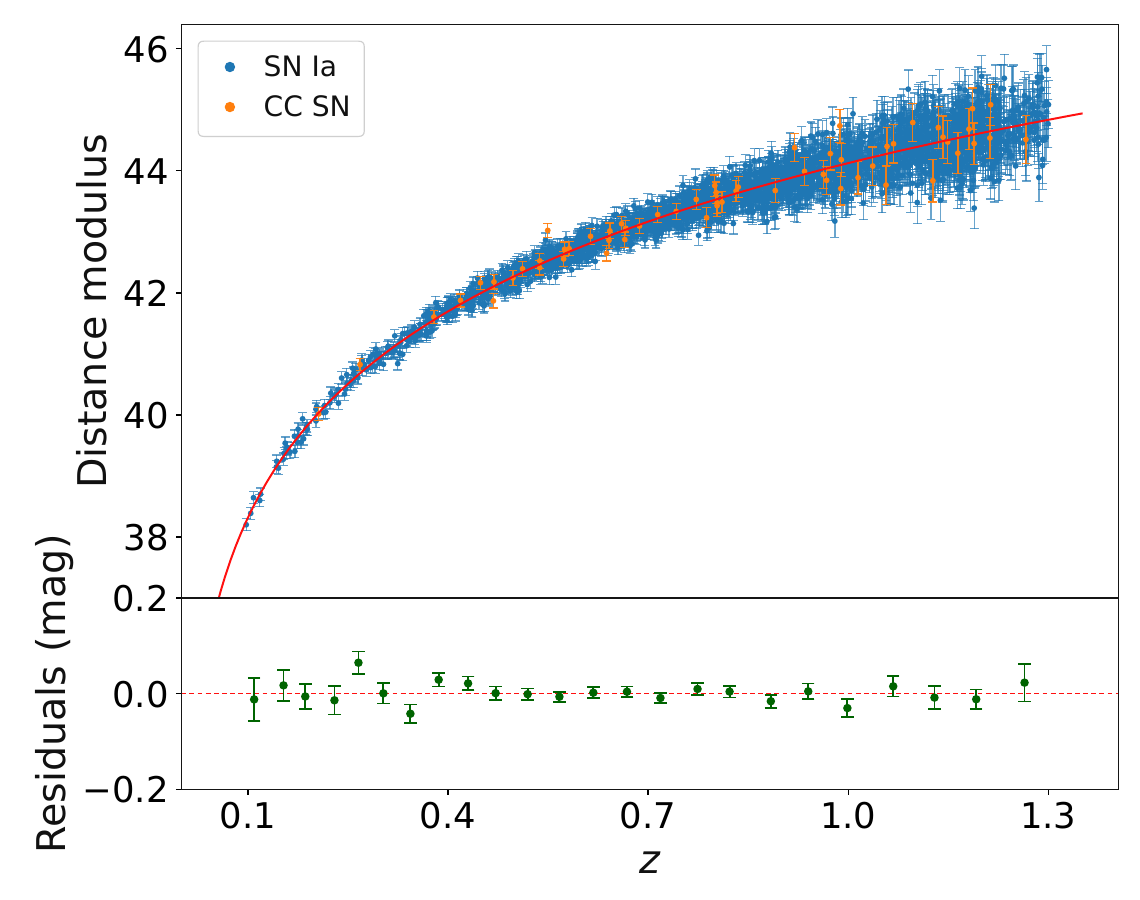}
\caption{Hubble diagram of CSST-UDF supernova. The upper panel shows mock data of distance moduli for SNe Ia (blue) and CCSNe (orange). The red curve shows the reference theoretical distance modulus. The lower panel shows the binned residuals (green) relative to this curve.}
\label{fig:sn-hubble}
\end{figure}

Our mock CSST-UDF SN~Ia dataset builds on the light-curve simulations of Ref.~\citep{Wang2024} and the photometric classification and binned analysis of Ref.~\citep{Wang2026SNRNN}, which employ the \texttt{SALT3} light-curve model \citep{Kenworthy2021} and BEAMS with Bias Corrections (BBC) \citep{KesslerScolnic2017}.
The input catalog groups 2,708 photometrically classified simulated events (2,648 SNe Ia and 60 core-collapse supernovae (CCSNe)) into 24 redshift bins spanning $0.11 \lesssim z_{\mathrm{eff}} \lesssim 1.26$.
We adopt the effective redshifts $z_{\mathrm{eff},i}$ and diagonal uncertainties $\sigma_i$ of these bins, which already incorporate the impact of residual core-collapse contamination from the upstream BBC pipeline.
To maintain self-consistency with our fiducial cosmology, we recompute the binned apparent magnitudes via Equation~\eqref{eq:sn_mag} with $M_B = -19.25$ and add an independent Gaussian noise realization drawn from $\mathcal{N}(0, \sigma_i^2)$ to each bin, yielding the mock data vector $m_{B,i}^{\mathrm{mock}}$.
The resulting supernova Hubble diagram and binned residuals are shown in Figure~\ref{fig:sn-hubble}.

\subsection{Likelihood and MCMC Analysis} \label{sec3.4}

We treat the photometric $3\times 2\mathrm{pt}$, spectroscopic galaxy clustering, and UDF SNe Ia datasets as statistically independent.
Neglecting cross-covariances between the photometric and spectroscopic observables is motivated by previous studies showing that such cross-terms have only a small impact on cosmological parameter constraints under comparable survey and modeling assumptions \citep{TaylorMarkovic2022,Euclid_6x2pt}, while the $9\,\mathrm{deg}^2$ UDF SN~Ia sample probes background distances over a tiny fraction of the wide-field footprint and carries negligible cross-covariance with LSS two-point statistics.
The joint log-likelihood function is then can be estimated as
\begin{equation}
    \ln \mathcal{L}(\boldsymbol{\theta}) \propto -\frac{1}{2}\left[\chi^2_{3\times 2\mathrm{pt}}(\boldsymbol{\theta}) + \chi^2_{\mathrm{spec}}(\boldsymbol{\theta}) + \chi^2_{\mathrm{SN}}(\boldsymbol{\theta})\right],
    \label{eq:joint_like}
\end{equation}
where $\boldsymbol{\theta}$ denotes the vector of sampled parameters.
For the photometric $3\times 2\mathrm{pt}$ probe, assuming a Gaussian likelihood \citep{Hu2026PBH} gives
\begin{equation}
    \chi^2_{3\times 2\mathrm{pt}}(\boldsymbol{\theta})
    = \boldsymbol{\Delta}_{3\times 2\mathrm{pt}}^{\mathsf{T}}(\boldsymbol{\theta})\,
      \mathbf{C}_{3\times 2\mathrm{pt}}^{-1}\,
      \boldsymbol{\Delta}_{3\times 2\mathrm{pt}}(\boldsymbol{\theta}),
    \label{eq:3x2pt_chi-square}
\end{equation}
where $\boldsymbol{\Delta}_{3\times 2\mathrm{pt}}(\boldsymbol{\theta}) = \mathbf{d}_{3\times 2\mathrm{pt}} - \mathbf{t}_{3\times 2\mathrm{pt}}(\boldsymbol{\theta})$ is the residual between the 254-element mock data vector and the theoretical prediction, and $\mathbf{C}_{3\times 2\mathrm{pt}}$ is the fixed covariance matrix from Section~\ref{sec3.1}.

In the spectroscopic galaxy clustering analysis, following Refs.~\citep{Grieb2016} and \citep{Miao2024BAO}, the block-diagonal covariance across the five redshift bins and 20 wavenumber shells (see Section~\ref{sec3.2}) yields
\begin{equation}
    \chi^2_{\mathrm{spec}}(\boldsymbol{\theta})
    = \sum_{a=1}^{5} \sum_{i=1}^{20}
      \boldsymbol{\Delta}_{ai}^{\mathsf{T}}(\boldsymbol{\theta})
      \left[\mathbf{C}^{a}(k_i, k_i)\right]^{-1}
      \boldsymbol{\Delta}_{ai}(\boldsymbol{\theta}),
    \label{eq:spec_chi-square}
\end{equation}
where $\boldsymbol{\Delta}_{ai}(\boldsymbol{\theta}) = \mathbf{d}_a(k_i) - \mathbf{t}_a(k_i;\,\boldsymbol{\theta})$ is the residual vector of the shell-averaged multipoles and $\mathbf{C}^{a}(k_i, k_i)$ is the corresponding $3\times 3$ covariance block.

For the 24-bin SNe Ia dataset, following the binned BBC likelihood of Ref.~\citep{Wang2026SNRNN}, we define the uncalibrated residual in bin $i$ as $r_i(\boldsymbol{\theta}) = m_{B,i}^{\mathrm{mock}} - \mu_{\mathrm{SN}}(z_{\mathrm{eff},i};\,\boldsymbol{\theta})$ and the inverse-variance-weighted best-fit zero point as $\widehat{M}_B(\boldsymbol{\theta}) = \bigl[\sum_{i=1}^{24} r_i(\boldsymbol{\theta})/\sigma_i^2\bigr] / \bigl[\sum_{i=1}^{24} 1/\sigma_i^2\bigr]$.
As noted in Section~\ref{sec2.4}, for our fixed diagonal uncertainties, profiling over $M_B$ via $\widehat{M}_B(\boldsymbol{\theta})$ is equivalent (depending on an additive constant) to analytic marginalization with a flat prior \citep{Goliath2001,Conley2011}, yielding
\begin{equation}
    \chi^2_{\mathrm{SN}}(\boldsymbol{\theta})
    = \sum_{i=1}^{24}
      \frac{\left[r_i(\boldsymbol{\theta}) - \widehat{M}_B(\boldsymbol{\theta})\right]^2}{\sigma_i^2}.
    \label{eq:sn_chi-square}
\end{equation}

\begin{table}[!ht]
\centering
\caption{Fiducial values, priors, marginalized median values, and $1\sigma$ uncertainties of the free parameters for the CSST surveys. $U(a,b)$ denotes a uniform prior for a parameter range $[a,b]$. The relative accuracies of the cosmological parameters are also shown in brackets.}
\label{tab:1}
\scriptsize
\setlength{\tabcolsep}{3pt}
\renewcommand{\arraystretch}{1.14}
\begin{tabular}{@{}cccccc@{}}
\toprule
Parameter & \shortstack{Fiducial\\Value} & Prior &
\shortstack{Spec-$z$ galaxy\\Clustering + SNe Ia} &
\shortstack{\(3\times 2\mathrm{pt}\)} &
\shortstack{Joint\\Probes} \\
\midrule
\multicolumn{6}{c}{\textbf{Cosmological parameters}} \\
\(\Omega_m\) & 0.32 & \(U(0,0.6)\) & \(0.320^{+0.012}_{-0.011}\)~(3.595\%) & \(0.320^{+0.019}_{-0.017}\)~(5.587\%) & \(0.321^{+0.009}_{-0.009}\)~(2.852\%) \\
\(\Omega_b\) & 0.048 & \(U(0.01,0.1)\) & \(0.046^{+0.006}_{-0.006}\)~(13.164\%) & \(0.047^{+0.005}_{-0.005}\)~(10.180\%) & \(0.047^{+0.003}_{-0.003}\)~(6.525\%) \\
\(h\) & 0.6774 & \(U(0.4,1)\) & \(0.685^{+0.046}_{-0.044}\)~(6.549\%) & \(0.691^{+0.077}_{-0.056}\)~(9.645\%) & \(0.681^{+0.031}_{-0.030}\)~(4.443\%) \\
\(n_s\) & 0.96 & \(U(0.8,1.2)\) & \(0.953^{+0.041}_{-0.042}\)~(4.320\%) & \(0.943^{+0.046}_{-0.047}\)~(4.925\%) & \(0.953^{+0.025}_{-0.025}\)~(2.639\%) \\
\(\sigma_8\) & 0.8 & \(U(0.4,1.2)\) & \(0.798^{+0.030}_{-0.029}\)~(3.658\%) & \(0.803^{+0.026}_{-0.025}\)~(3.191\%) & \(0.801^{+0.015}_{-0.015}\)~(1.836\%) \\
\midrule
\multicolumn{6}{c}{\textbf{Modified gravity parameters}} \\
\(\mu_0\) & 0 & \(U(-3,3)\) & \(0.222^{+0.425}_{-0.400}\) & \(0.032^{+0.461}_{-0.404}\) & \(0.112^{+0.228}_{-0.239}\) \\
\(\Sigma_0\) & 0 & \(U(-3,3)\) & \(1.294^{+1.158}_{-1.164}\) & \(-0.004^{+0.078}_{-0.070}\) & \(-0.003^{+0.059}_{-0.055}\) \\
\midrule
\multicolumn{6}{c}{\textbf{Intrinsic alignment parameters}} \\
\(A_{\mathrm{IA}}\) & 1 & \(U(-5,5)\) & \textemdash & \(1.014^{+0.092}_{-0.082}\)~(8.555\%) & \(1.002^{+0.055}_{-0.052}\)~(5.333\%) \\
\(\eta_{\mathrm{IA}}\) & 0 & \(U(-5,5)\) & \textemdash & \(-0.026^{+0.079}_{-0.083}\) & \(-0.018^{+0.075}_{-0.077}\) \\
\midrule
\multicolumn{6}{c}{\textbf{Baryonic feedback parameter}} \\
\(\log_{10}(T_{\mathrm{AGN}}/\mathrm{K})\) & 7.8 & \(U(7.4,8.3)\) & \(7.846^{+0.306}_{-0.303}\)~(3.885\%) & \(7.762^{+0.108}_{-0.101}\)~(1.351\%) & \(7.771^{+0.066}_{-0.064}\)~(0.832\%) \\
\midrule
\multicolumn{6}{c}{\textbf{Photo-$z$ galaxy bias parameters}} \\
\(b^1\) & 1.252 & \(U(0,5)\) & \textemdash & \(1.248^{+0.022}_{-0.022}\) & \(1.250^{+0.020}_{-0.019}\) \\
\(b^2\) & 1.756 & \(U(0,5)\) & \textemdash & \(1.756^{+0.042}_{-0.041}\) & \(1.766^{+0.031}_{-0.030}\) \\
\(b^3\) & 2.26 & \(U(0,5)\) & \textemdash & \(2.261^{+0.074}_{-0.069}\) & \(2.279^{+0.052}_{-0.049}\) \\
\(b^4\) & 3.436 & \(U(0,5)\) & \textemdash & \(3.448^{+0.131}_{-0.123}\) & \(3.474^{+0.096}_{-0.090}\) \\
\midrule
\multicolumn{6}{c}{\textbf{Photo-$z$ shift parameters}} \\
\(\Delta z^1\) & 0 & \(U(-0.1,0.1)\) & \textemdash & \(-0.001^{+0.018}_{-0.018}\) & \(-0.004^{+0.014}_{-0.014}\) \\
\(\Delta z^2\) & 0 & \(U(-0.1,0.1)\) & \textemdash & \(0.001^{+0.018}_{-0.017}\) & \(-0.003^{+0.014}_{-0.013}\) \\
\(\Delta z^3\) & 0 & \(U(-0.1,0.1)\) & \textemdash & \(0.003^{+0.022}_{-0.022}\) & \(-0.002^{+0.017}_{-0.017}\) \\
\(\Delta z^4\) & 0 & \(U(-0.1,0.1)\) & \textemdash & \(0.003^{+0.028}_{-0.027}\) & \(-0.002^{+0.024}_{-0.022}\) \\
\midrule
\multicolumn{6}{c}{\textbf{Photo-$z$ scatter scaling parameters}} \\
\(\sigma_z^1/\sigma_{z,\mathrm{fid}}\) & 1 & \(U(0.5,1.5)\) & \textemdash & \(1.030^{+0.114}_{-0.124}\) & \(1.042^{+0.101}_{-0.108}\) \\
\(\sigma_z^2/\sigma_{z,\mathrm{fid}}\) & 1 & \(U(0.5,1.5)\) & \textemdash & \(1.010^{+0.112}_{-0.113}\) & \(0.989^{+0.093}_{-0.090}\) \\
\(\sigma_z^3/\sigma_{z,\mathrm{fid}}\) & 1 & \(U(0.5,1.5)\) & \textemdash & \(1.012^{+0.127}_{-0.127}\) & \(1.005^{+0.118}_{-0.115}\) \\
\(\sigma_z^4/\sigma_{z,\mathrm{fid}}\) & 1 & \(U(0.5,1.5)\) & \textemdash & \(1.030^{+0.275}_{-0.293}\) & \(1.010^{+0.271}_{-0.284}\) \\
\midrule
\multicolumn{6}{c}{\textbf{Multiplicative shear calibration parameters}} \\
\(m_1\) & 0 & \(U(-0.1,0.1)\) & \textemdash & \(0.000^{+0.039}_{-0.036}\) & \(0.007^{+0.028}_{-0.030}\) \\
\(m_2\) & 0 & \(U(-0.1,0.1)\) & \textemdash & \(-0.003^{+0.040}_{-0.037}\) & \(0.004^{+0.029}_{-0.030}\) \\
\(m_3\) & 0 & \(U(-0.1,0.1)\) & \textemdash & \(-0.003^{+0.042}_{-0.038}\) & \(0.004^{+0.029}_{-0.030}\) \\
\(m_4\) & 0 & \(U(-0.1,0.1)\) & \textemdash & \(-0.003^{+0.043}_{-0.039}\) & \(0.005^{+0.029}_{-0.030}\) \\
\midrule
\multicolumn{6}{c}{\textbf{Spec-$z$ galaxy bias parameters}} \\
\(b_{\mathrm{spec},1}\) & 1.126 & \(U(0,5)\) & \(1.128^{+0.052}_{-0.049}\) & \textemdash & \(1.123^{+0.039}_{-0.039}\) \\
\(b_{\mathrm{spec},2}\) & 1.378 & \(U(0,5)\) & \(1.403^{+0.064}_{-0.060}\) & \textemdash & \(1.387^{+0.030}_{-0.030}\) \\
\(b_{\mathrm{spec},3}\) & 1.63 & \(U(0,5)\) & \(1.673^{+0.092}_{-0.084}\) & \textemdash & \(1.648^{+0.039}_{-0.036}\) \\
\(b_{\mathrm{spec},4}\) & 1.882 & \(U(0,5)\) & \(1.930^{+0.118}_{-0.109}\) & \textemdash & \(1.896^{+0.049}_{-0.047}\) \\
\(b_{\mathrm{spec},5}\) & 2.134 & \(U(0,5)\) & \(2.185^{+0.143}_{-0.132}\) & \textemdash & \(2.143^{+0.059}_{-0.056}\) \\
\bottomrule
\end{tabular}
\end{table}

\begin{figure*}[!t]
\centering
\includegraphics[width=\textwidth]{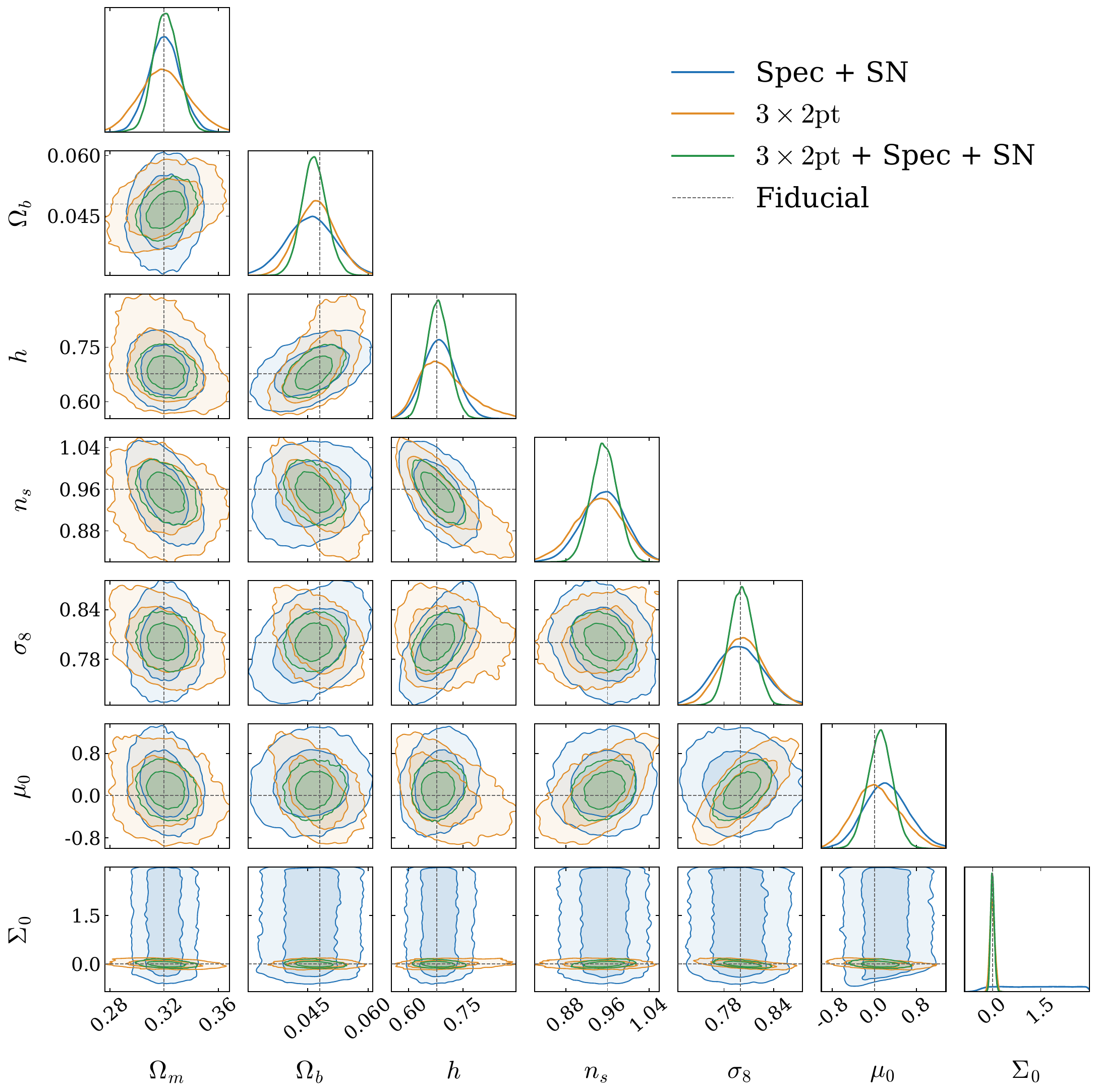}
\caption{Marginalized posterior distributions of the cosmological and modified gravity parameters from spectroscopic galaxy clustering combined with SNe Ia (blue), photometric $3\times 2\mathrm{pt}$ (orange), and their joint analysis (green). Diagonal panels show the 1D PDFs, while off-diagonal panels show the 68\% and 95\% credible regions. The dashed gray lines indicate the fiducial values.}
\label{fig:all-probes-cosmology-mg}
\end{figure*}

In the joint analysis, the sampled parameter vector $\boldsymbol{\theta}$ comprises 31 free parameters: 5 standard cosmological parameters, 2 MG parameters $(\mu_0, \Sigma_0)$, and 24 astrophysical and observational nuisance parameters, whose fiducial values, priors, and probe-specific subsets are summarized in Table~\ref{tab:1}.
Rather than imposing $\mu_0 < 2\Sigma_0 + 1$ as an explicit prior \citep{Abbott2023,Ishak2025}, we reject evaluations where the \texttt{dverk} solver in \texttt{ISiTGR} fails ($\mu_0 \ge 2\Sigma_0 + 1$), inducing an effective lower boundary $\Sigma_0 > (\mu_0 - 1)/2$ in the spectroscopic clustering + SNe Ia posterior due to its lack of lensing sensitivity (see Figure~\ref{fig:all-probes-cosmology-mg} and Table~\ref{tab:1}).
We then sample the posterior distribution using the affine-invariant ensemble MCMC sampler \texttt{emcee} \citep{GoodmanWeare2010,Foreman-Mackey2013}, running 110 walkers for 20,000 steps each and discarding the first 30\% of each chain as burn-in.

\section{Constraint Results} \label{sec4}

In Figure~\ref{fig:all-probes-cosmology-mg}, we show the marginalized posterior contour maps of the cosmological, baryonic feedback, and modified gravity parameters for CSST photometric $3\times 2\mathrm{pt}$, spectroscopic galaxy clustering + SNe Ia, and their joint constraints, displaying the $68\%$ and $95\%$ credible regions together with the 1D marginalized posterior distribution functions (PDFs).
All parameter constraint results (marginalized medians and $68\%$ credible intervals) are summarized in Table~\ref{tab:1}, while the marginalized posterior contours for the remaining nuisance parameters are presented in Figures~\ref{fig:nuisance-ia-shear}--\ref{fig:nuisance-spec-bias} in Appendix~\ref{app:nuisance}.

For the MG parameters, the photometric $3\times 2\mathrm{pt}$ analysis alone yields $\mu_0 = 0.032^{+0.461}_{-0.404}$ and $\Sigma_0 = -0.004^{+0.078}_{-0.070}$, and $\Sigma_0$ can be tightly constrained through its direct sensitivity to the Weyl potential. For  the spectroscopic galaxy clustering + SNe Ia case, which probes structure growth via RSD and background geometry via BAO/AP and SNe Ia without direct lensing sensitivity ($\Sigma_0$), it gives $\mu_0 = 0.222^{+0.425}_{-0.400}$.
Both individual probe combinations recover the fiducial GR values ($\mu_0 = \Sigma_0 = 0$) well within $1\sigma$ (within $\sim 0.5\sigma$ for $\mu_0$ and $0.1\sigma$ for $\Sigma_0$ in $3\times 2\mathrm{pt}$), with mild statistical fluctuations from our noisy mock realizations and complementary degeneracy orientations in the $(\mu_0, \Omega_m, h, n_s, \sigma_8)$ subspace (see Figure~\ref{fig:all-probes-cosmology-mg}).
Combining all probes can effectively break the parameter degeneracies, tightening the joint constraints to $\mu_0 = 0.112^{+0.228}_{-0.239}$ and $\Sigma_0 = -0.003^{+0.059}_{-0.055}$, which are consistent with the fiducial values within $\sim 0.5\sigma$.
This represents an improvement on $\mu_0$ by a factor of $\sim 1.9$ ($\sim 1.8$) relative to $3\times 2\mathrm{pt}$ (spectroscopic clustering + SNe Ia) alone, alongside a $\sim 23\%$ tightening on $\Sigma_0$.

Relative to current observations, the CSST $3\times 2\mathrm{pt}$ analysis can improve the precision on $\Sigma_0$ by a factor of $\sim 5$ over the Stage-III DES-Y3 $3\times 2\mathrm{pt}$ measurement ($\Sigma_0 = 0.6 \pm 0.4$~\citep{Abbott2023}).
Meanwhile, the CSST spectroscopic galaxy clustering + SNe Ia precision on $\mu_0$ is comparable to the Stage-IV DESI full-shape + BAO result ($\mu_0 = 0.11^{+0.45}_{-0.54}$~\citep{Ishak2025}).
Notably, our CSST joint constraint accuracy with $(\sigma_{\mu_0}, \sigma_{\Sigma_0}) \approx (0.2, 0.06)$ closely matches the precision of current multi-experiment combinations, including DESI + CMB-nl (CMB without lensing) + DES-Y3 ($\mu_0 = 0.04 \pm 0.22$, $\Sigma_0 = 0.044 \pm 0.047$~\citep{Ishak2025}) and KiDS-Legacy + CMB + DESI + SN ($\mu_0 = 0.21 \pm 0.21$, $\Sigma_0 = 0.149 \pm 0.051$\citep{Du2026KiDS}).
Comparing with other Stage-IV forecasts, the uncertainties of $(\sigma_{\mu_0}, \sigma_{\Sigma_0})$ from $3\times 2\mathrm{pt}$ analyses of Roman \citep{Wenzl2022} and LSST \citep{Fang2022} can reach $(0.20, 0.077)$ and $(0.35, 0.070)$, respectively.
For $Euclid$, the forecasts give $\sigma_{\mu_0} = 0.53$ from spectroscopic clustering, $(\sigma_{\mu_0}, \sigma_{\Sigma_0}) = (2.78, 0.35)$ [$(1.69, 0.22)$] from $3\times 2\mathrm{pt}$, and $(\sigma_{\mu_0}, \sigma_{\Sigma_0}) = (0.24, 0.03)$ [$(0.23, 0.03)$] from the joint analysis under super-screened (unscreened) nonlinear matter power spectrum assumptions \citep{Euclid2026MG,Euclid2026MGReview}.
Therefore, CSST can achieve constraining power on MG comparable to or even better than that of other Stage-IV surveys.



For the standard cosmological parameters, the photometric $3\times 2\mathrm{pt}$ analysis alone achieves relative $1\sigma$ uncertainties of $5.6\%$, $9.6\%$, $3.2\%$, $10.2\%$, and $4.9\%$ on $\Omega_m$, $h$, $\sigma_8$, $\Omega_b$, and $n_s$,  respectively.
Adding the data of CSST spectroscopic galaxy clustering and SNe Ia observations, which individually constrain $\Omega_m$, $h$, and $\sigma_8$ to $3.6\%$, $6.5\%$, and $3.7\%$, respectively, tightens the $3\times 2\mathrm{pt}$ constraints by a factor of $\sim 1.6\text{--}2.2$, yielding joint relative precisions of $2.9\%$ on $\Omega_m$, $4.4\%$ on $h$, and $1.8\%$ on $\sigma_8$ (with $6.5\%$ on $\Omega_b$, and $2.6\%$ on $n_s$).
This gain is mainly driven by the strong geometric constraints on the expansion history from SNe Ia and BAO/AP measurements in spectroscopic clustering, which break the degeneracies among $\Omega_m$, $\sigma_8$, and the MG parameters.

In addition, we also explore the constraints on the 24 astrophysical and observational nuisance parameters (see Table~\ref{tab:1} and Figures~\ref{fig:nuisance-ia-shear}--\ref{fig:nuisance-spec-bias}).
Even under broad, uninformative flat priors, the joint multi-probe analysis strongly self-calibrates the key astrophysical systematics (e.g. intrinsic alignments, baryonic feedback, and photometric/spectroscopic galaxy biases) and substantially tightens the observational photo-$z$ and shear-calibration parameters relative to their priors.
All 24 nuisance parameters are recovered within $\sim 1\sigma$ of their fiducial values, confirming that CSST's multi-probe synergy effectively controls major systematics without compromising the cosmological or modified gravity constraints.

\section{Summary and Outlook} \label{sec5}

Testing general relativity on cosmological scales is a key scientific objective of Stage-IV large-scale structure surveys \citep{Euclid2026MGReview,Leonard2026}.
In this work, we have forecasted the constraining power of CSST multi-probe observations---combining photometric $3\times 2\mathrm{pt}$ correlations, spectroscopic galaxy clustering, and UDF SNe Ia---on the phenomenological MG parameters $(\mu_0, \Sigma_0)$ and standard cosmological parameters within a flat $\Lambda\mathrm{CDM}$ background.
For each probe, we construct mock observations and Gaussian covariances grounded in CSST survey specifications, including COSMOS-based photo-$z$ distributions, zCOSMOS-derived effective spectroscopic number densities \citep{Lilly2009}, and BBC-binned UDF SN~Ia distances \citep{Wang2026SNRNN}, and perform a 31-parameter MCMC inference including 24 astrophysical and observational nuisance parameters.

Our forecast demonstrates strong complementarity among CSST's photometric imaging, slitless spectroscopic, and supernova surveys.
Photometric $3\times 2\mathrm{pt}$ analysis alone tightly constrains the MG parameters to $\Sigma_0 = -0.004^{+0.078}_{-0.070}$ and $\mu_0 = 0.032^{+0.461}_{-0.404}$, whereas spectroscopic galaxy clustering + SNe Ia anchors the background geometry and structure growth to yield $\mu_0 = 0.222^{+0.425}_{-0.400}$.
Combining all three probes breaks parameter degeneracies, tightening the joint constraints to $\mu_0 = 0.112^{+0.228}_{-0.239}$ and $\Sigma_0 = -0.003^{+0.059}_{-0.055}$, improving $\mu_0$ precision by a factor of $\sim 1.9$ ($\sim 1.8$) over $3\times 2\mathrm{pt}$ (spectroscopic clustering + SNe Ia) alone and tightening $\Sigma_0$ by $\sim 23\%$.
Simultaneously, the joint analysis constrains $\Omega_m$, $h$, and $\sigma_8$ to $2.9\%$, $4.4\%$, and $1.8\%$, respectively, without external CMB or BBN priors, while self-calibrating baryonic feedback ($0.8\%$), intrinsic alignments ($5.3\%$), and galaxy biases ($1.6\%\text{--}3.5\%$) and recovering all 24 nuisance parameters within $\sim 1\sigma$ of their fiducial values, which are comparable to the results of other Stage-IV surveys, e.g., $Euclid$, Roman, and LSST \citep{Wenzl2022,Fang2022,Euclid2026MG,Euclid2026MGReview}.

Looking ahead, these constraints can be tightened further by lowering the spectroscopic systematic noise, better nonlinear MG model, and combining with external probes, such as CMB, voids \citep{Song2024VSF,Xiong2026VoidLensing}, Fast Radio Burst (FRB) \citep{Feng2026Baryonic} and GW \citep{Song2024,Du2026,Su2026CSSTGW}.
From a theoretical perspective, while the phenomenological $(\mu_0, \Sigma_0)$ parameterization provides a useful model-agnostic null test of GR, it is not derived from a covariant action and cannot exclude physical pathologies such as Ostrogradsky, ghost, gradient, and tachyonic instabilities.
By contrast, Horndeski scalar--tensor gravity \citep{Horndeski1974,Deffayet2011} yields strictly second-order field equations that evade Ostrogradsky instabilities by construction, while stability-enforced parameterizations within an effective field theory formulation \citep[e.g.,][]{Stolzner2026KiDS} systematically eliminate the remaining ghost, gradient, and tachyonic modes.
In future work, we will therefore extend this CSST multi-probe framework to explore Horndeski and other MG models, delivering physically viable cosmological tests beyond GR.

\acknowledgments
P.C.H. and Y.G. acknowledge the support from the CAS Project for Young Scientists in Basic Research (No. YSBR-92), and National Key R\&D Program of China grant Nos. 2022YFF0503404. H.T.M. acknowledges the support from the National Natural Science Foundation of China (NSFC, grant No. 12503008). X.L.C. acknowledges the support of the NSFC through grant Nos. 11473044 and 11973047, and the Chinese Academy of Science grants ZDKYYQ20200008, QYZDJ- SSW-SLH017, XDB 23040100, and XDA15020200. This work is also supported by science research grants from the China Manned Space Project with grant Nos. CMS-CSST- 2025-A02.

\FloatBarrier
\appendix
\section{Mock Power Spectra}
\label{app:mock-spectra}

\begin{figure}[!htbp]
\centering
\includegraphics[width=\columnwidth]{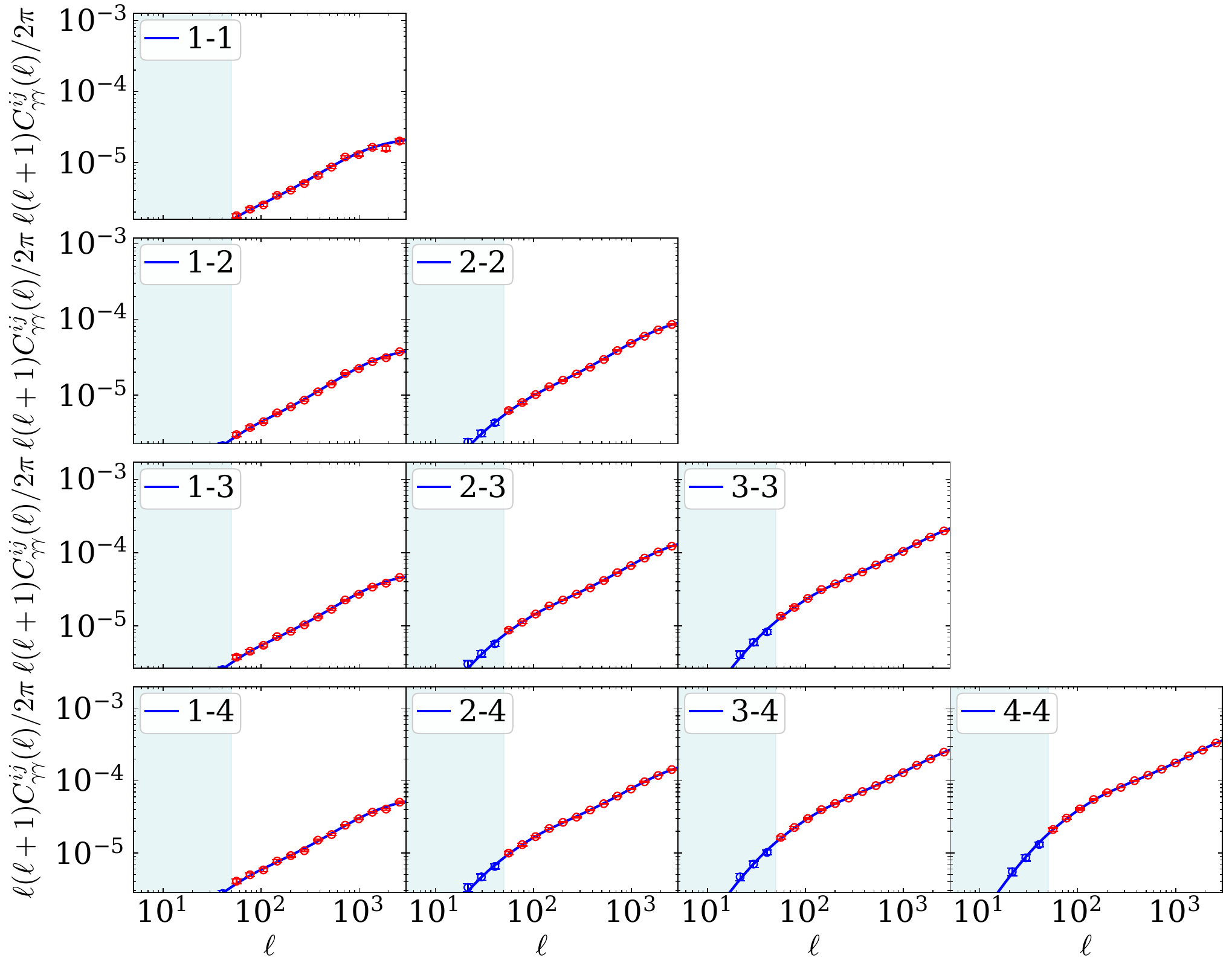}
\caption{Mock CSST cosmic shear angular power spectra $\ell(\ell+1)C_{\gamma\gamma}^{ij}(\ell)/(2\pi)$ for all ten auto- and cross-bin combinations among the four tomographic bins. Solid blue curves indicate the fiducial theoretical model, while points with $1\sigma$ error bars show the mock measurements, with red points denoting the retained data and blue points denoting discarded bandpowers. The light-blue shaded region on the left marks the large-scale cut at $\ell < 50$ imposed to limit Limber-approximation errors.}
\label{fig:mock-shear}
\end{figure}

\begin{figure}[!htbp]
\centering
\includegraphics[width=\columnwidth]{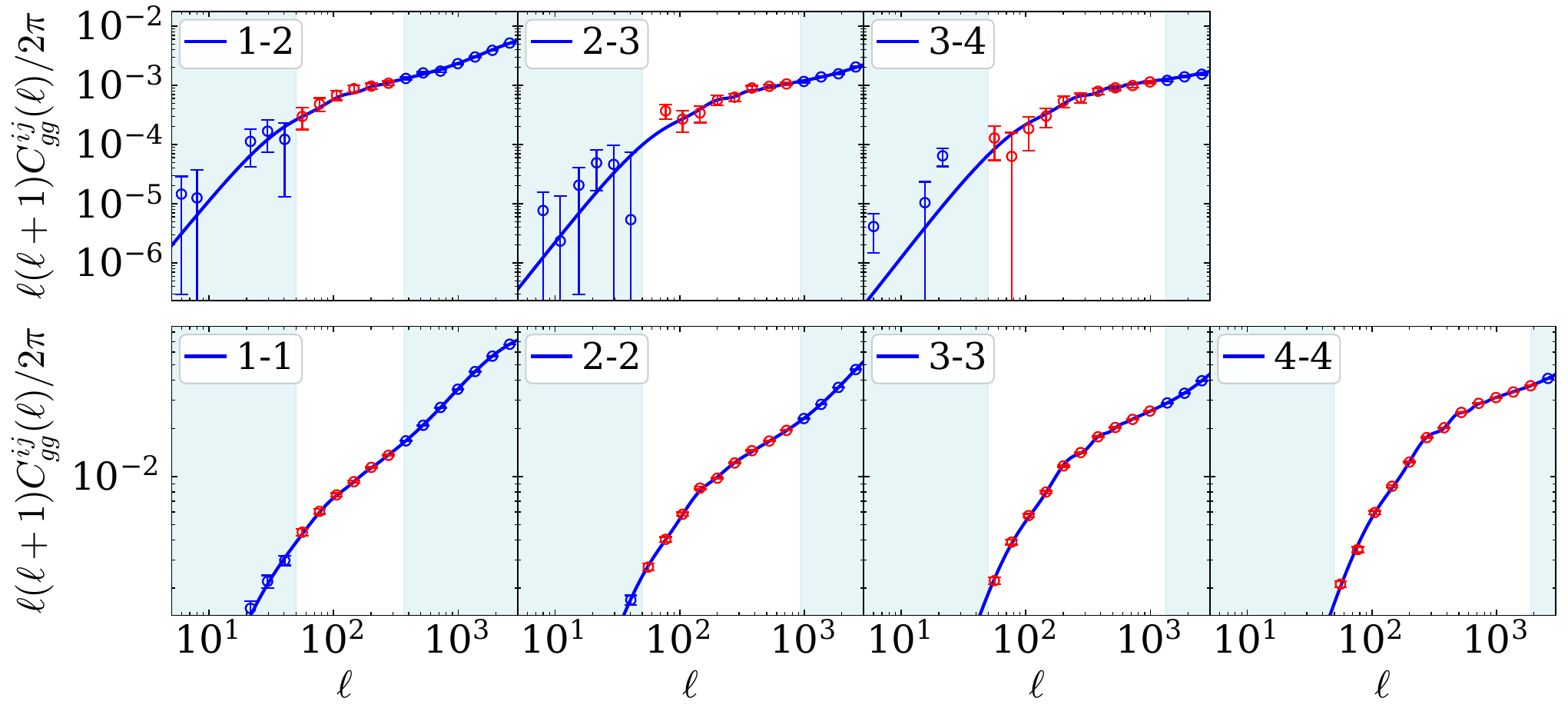}
\caption{Mock CSST photometric galaxy clustering angular power spectra $\ell(\ell+1)C_{gg}^{ij}(\ell)/(2\pi)$ across the four tomographic bins. Solid blue curves trace the fiducial theoretical model, and points with $1\sigma$ error bars show the mock measurements (red points are retained in the likelihood analysis, whereas blue points are excluded). The light-blue shaded bands mark the excluded multipole regimes at $\ell < 50$ (large-scale Limber-approximation cut) and $\ell > \ell_{\max}$ corresponding to $k_{\max} = 0.3\,\mathrm{Mpc}^{-1}$ (small-scale nonlinear cut).}
\label{fig:mock-gg}
\end{figure}

\begin{figure}[!htbp]
\centering
\includegraphics[width=\columnwidth]{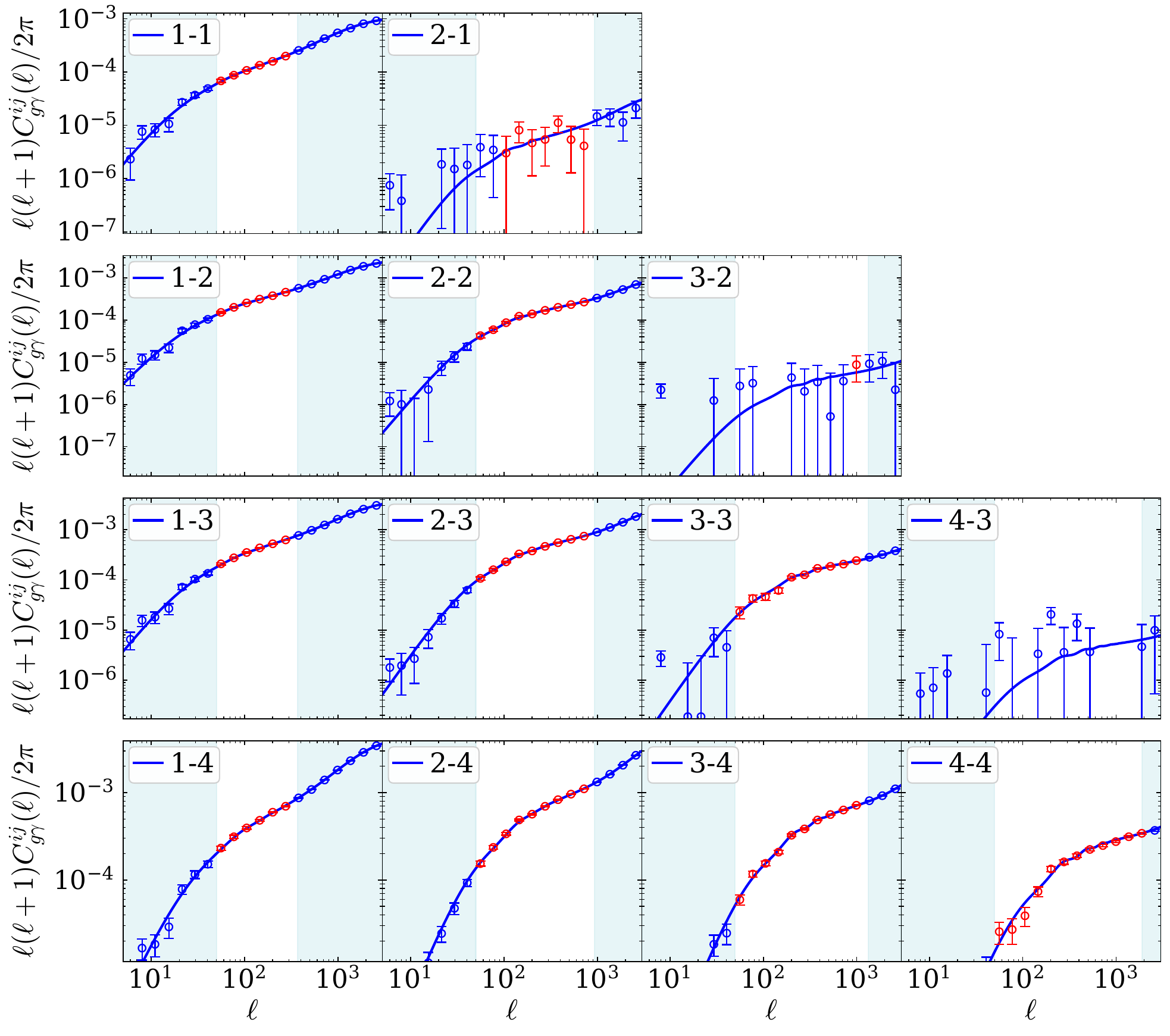}
\caption{Mock CSST galaxy--galaxy lensing angular cross-power spectra $\ell(\ell+1)C_{g\gamma}^{ij}(\ell)/(2\pi)$ for lens bin $i$ and source bin $j$ across the 13 plotted bin pairs (omitting $3\text{--}1$, $4\text{--}1$, and $4\text{--}2$, where the lens bin lies behind the source bin with negligible signal). Solid blue curves denote the fiducial theoretical model, and points with $1\sigma$ error bars represent the mock measurements: red points indicate the bandpowers retained in the likelihood analysis, whereas blue points denote data excluded either by the scale cuts (light-blue shaded bands at $\ell < 50$ for the Limber-approximation cut and $\ell > \ell_{\max}$ corresponding to $k_{\max} = 0.3\,\mathrm{Mpc}^{-1}$ for the nonlinear cut) or by the fiducial $\mathrm{S/N} < 1$ threshold.}
\label{fig:mock-ggl}
\end{figure}

\begin{figure}[!htbp]
\centering
\includegraphics[width=\columnwidth]{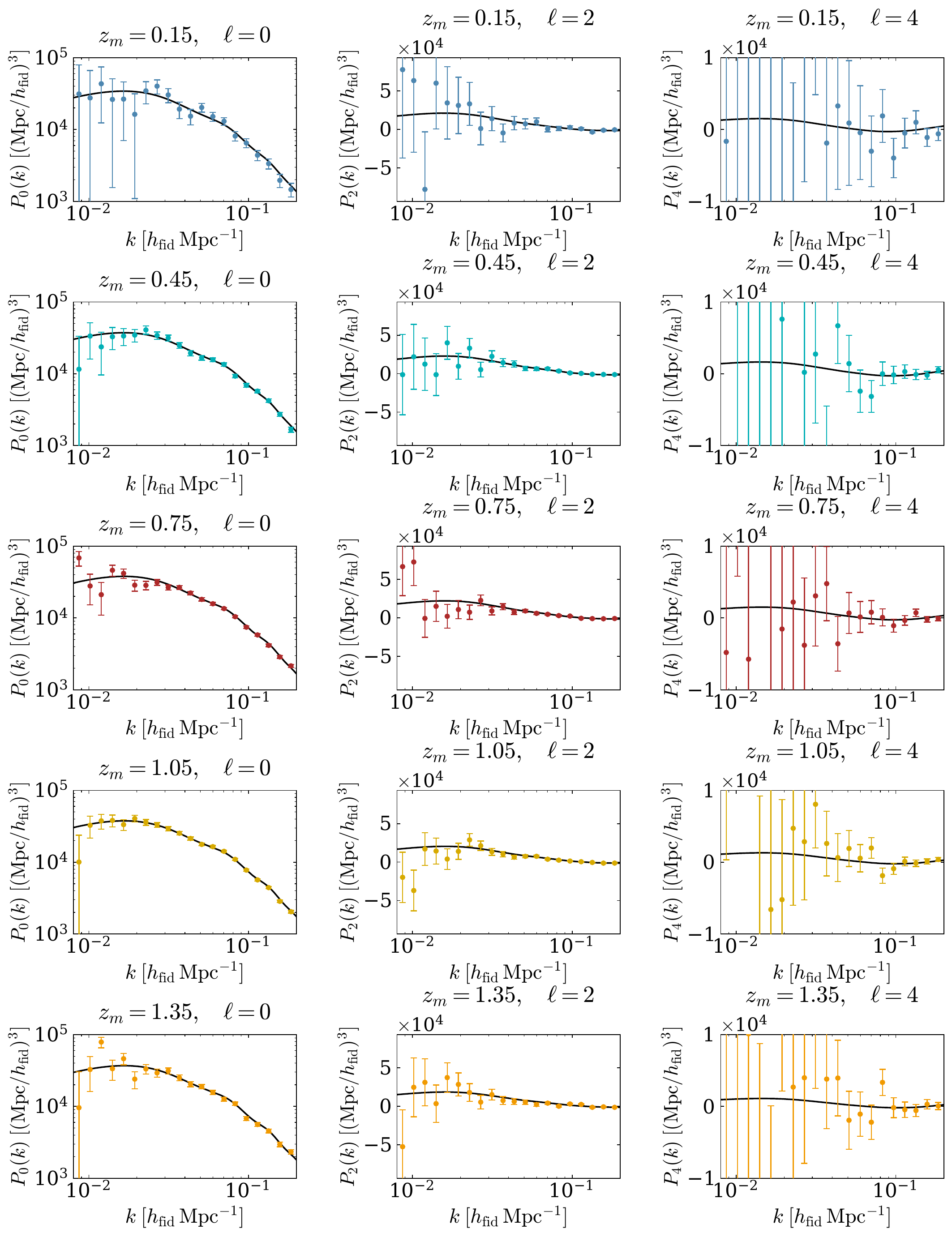}
\caption{Mock CSST noise-subtracted spectroscopic galaxy power-spectrum multipoles across the five redshift bins. From left to right, the three columns present the monopole $P_0(k)$ ($\ell = 0$), quadrupole $P_2(k)$ ($\ell = 2$), and hexadecapole $P_4(k)$ ($\ell = 4$). From top to bottom, the five rows correspond to the redshift bins centered at $z_{\mathrm{m}} = 0.15, 0.45, 0.75, 1.05$, and $1.35$, where $z_{\mathrm{m}}$ denotes the bin midpoint. Solid black curves trace the fiducial theoretical predictions, and colored points with $1\sigma$ error bars show the mock measurements, which incorporate correlated Gaussian random fluctuations drawn from the analytical covariance matrix to emulate statistical noise in real observations.}
\label{fig:mock-spec}
\end{figure}

Figures~\ref{fig:mock-shear}--\ref{fig:mock-spec} display the mock CSST power-spectrum measurements and corresponding fiducial theoretical predictions for the photometric $3\times 2\mathrm{pt}$ and spectroscopic galaxy clustering probes described in Section~\ref{sec3}.

\FloatBarrier
\section{Marginalized Constraints on Nuisance Parameters}
\label{app:nuisance}

\begin{figure}[!htbp]
\centering
\includegraphics[width=\columnwidth]{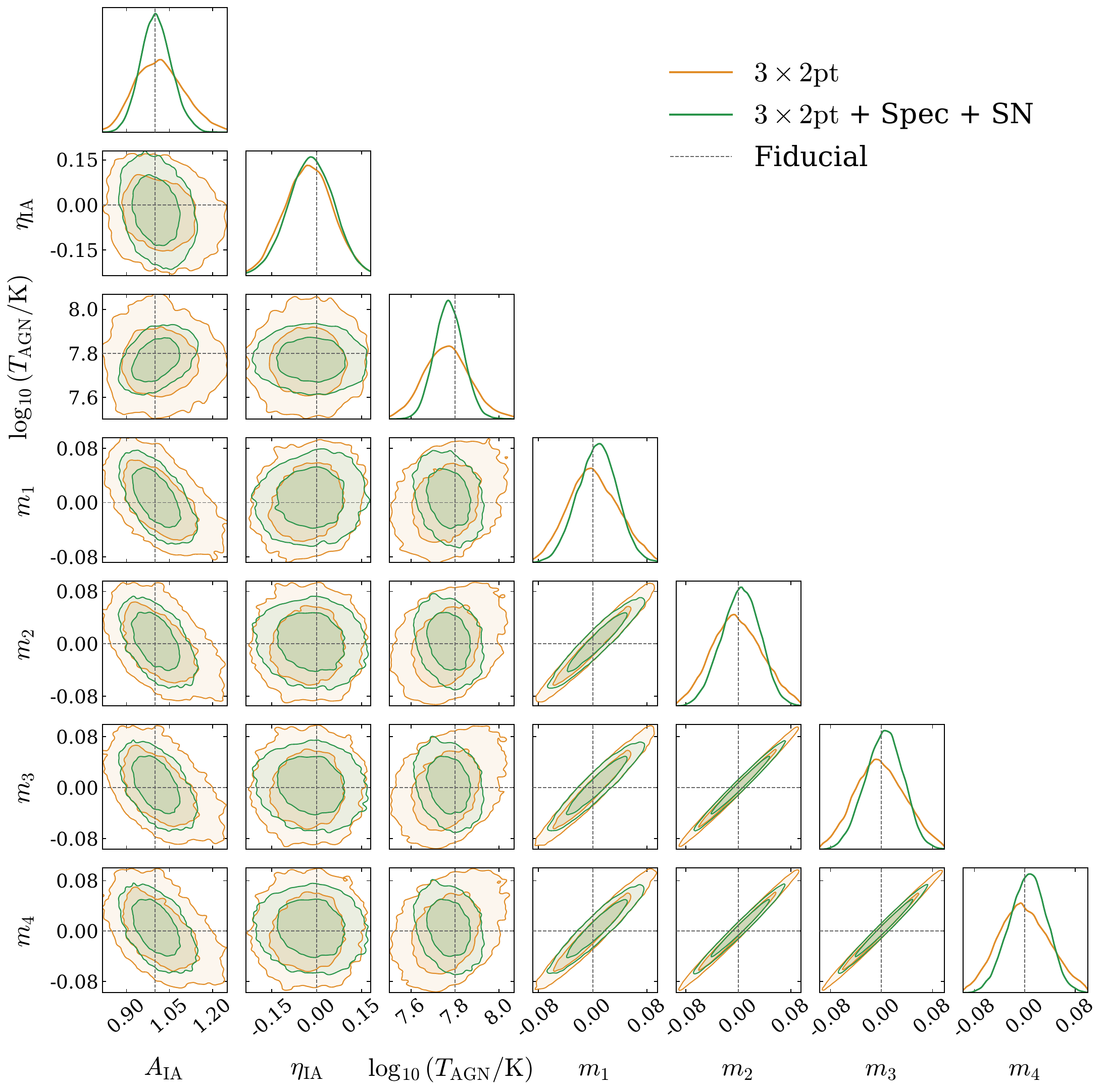}
\caption{Marginalized posterior contour plots and 1D PDFs of the intrinsic alignment parameters ($A_{\mathrm{IA}}, \eta_{\mathrm{IA}}$), the baryonic feedback parameter $\log_{10}(T_{\mathrm{AGN}}/\mathrm{K})$, and the multiplicative shear calibration parameters $m_i$ ($i = 1, \dots, 4$) in the four photometric tomographic bins from CSST photometric $3\times 2\mathrm{pt}$ (orange) and the joint $3\times 2\mathrm{pt}$, spectroscopic clustering, and SNe~Ia analysis (green). Contours enclose the $1\sigma$ ($68.3\%$) and $2\sigma$ ($95.5\%$) CLs alongside the diagonal 1D PDFs, while dashed gray horizontal and vertical lines mark the fiducial parameter values.}
\label{fig:nuisance-ia-shear}
\end{figure}

\begin{figure}[!htbp]
\centering
\includegraphics[width=\columnwidth]{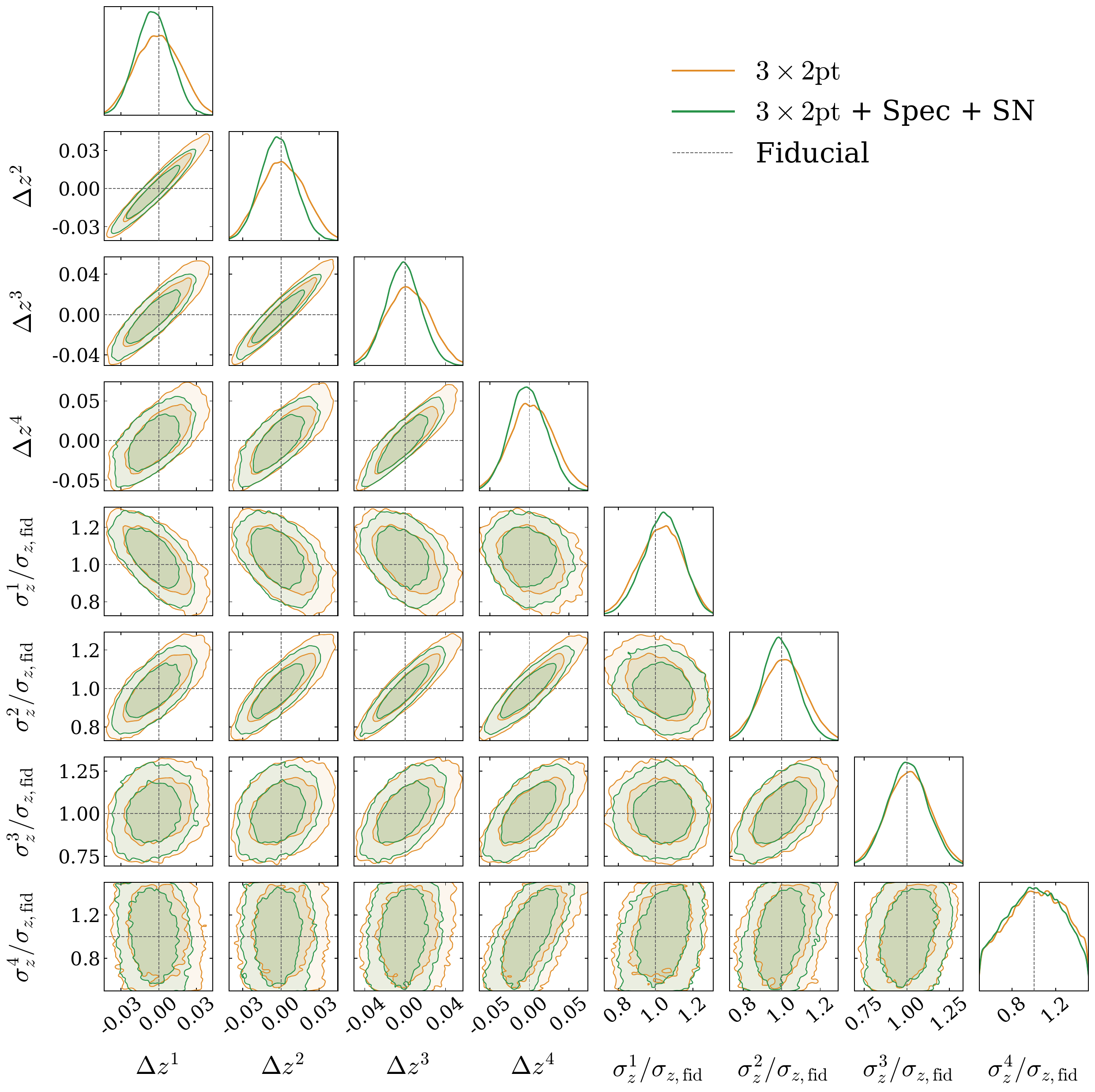}
\caption{Marginalized posterior contour plots and 1D PDFs of the photometric redshift offsets $\Delta z^i$ and scatter scaling parameters $\sigma_z^i/\sigma_{z,\mathrm{fid}}$ ($i = 1, \dots, 4$) across the four photometric tomographic bins from CSST photometric $3\times 2\mathrm{pt}$ (orange) and the joint $3\times 2\mathrm{pt}$, spectroscopic clustering, and SNe~Ia analysis (green). Contours enclose the $1\sigma$ ($68.3\%$) and $2\sigma$ ($95.5\%$) CLs alongside the diagonal 1D PDFs, while dashed gray horizontal and vertical lines mark the fiducial parameter values.}
\label{fig:nuisance-photoz}
\end{figure}

\begin{figure}[!htbp]
\centering
\includegraphics[width=\columnwidth]{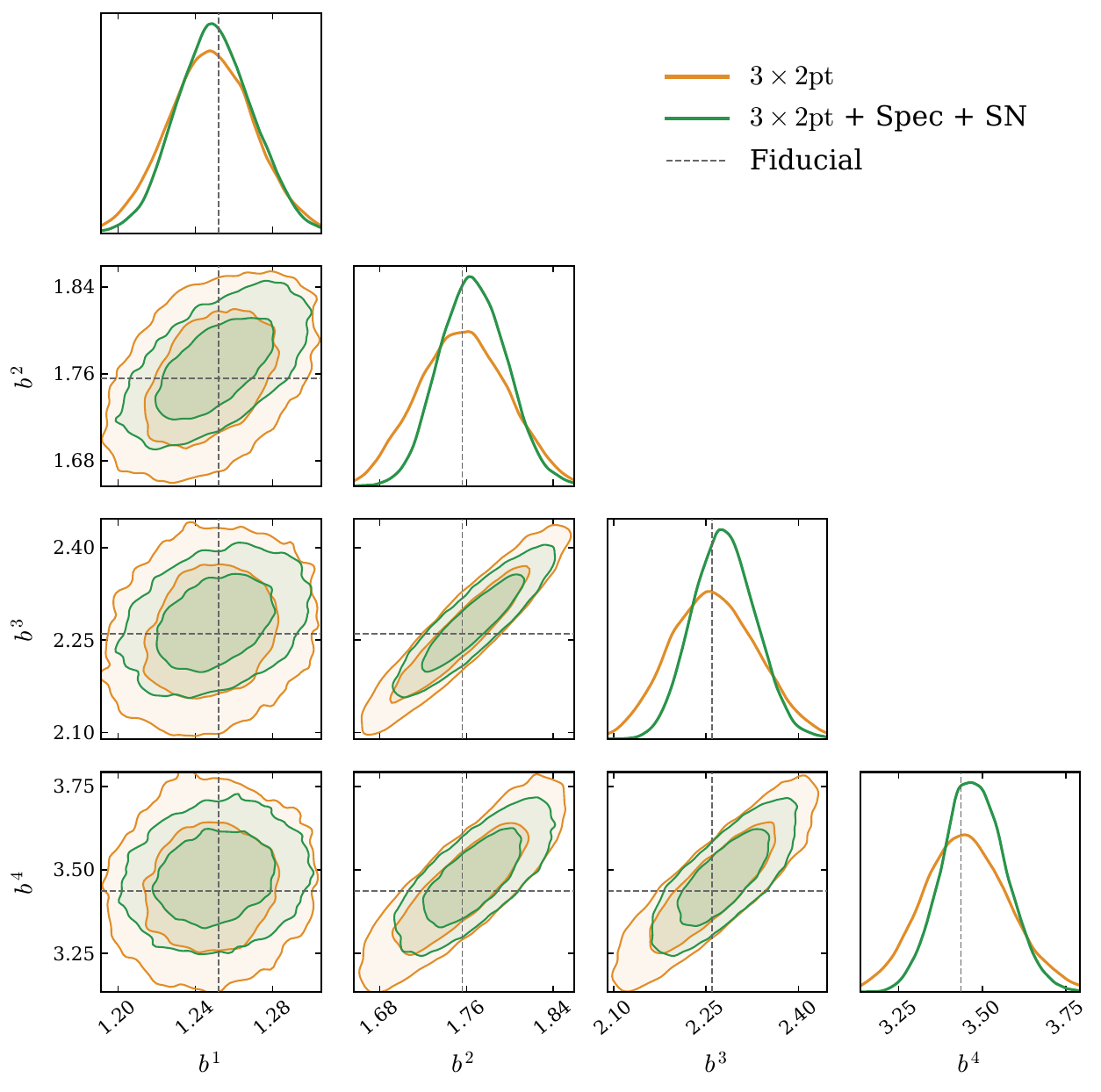}
\caption{Marginalized posterior contour plots and 1D PDFs of the photometric galaxy bias parameters $b^i$ ($i = 1, \dots, 4$) across the four photometric tomographic bins from CSST photometric $3\times 2\mathrm{pt}$ (orange) and the joint $3\times 2\mathrm{pt}$, spectroscopic clustering, and SNe~Ia analysis (green). Contours enclose the $1\sigma$ ($68.3\%$) and $2\sigma$ ($95.5\%$) CLs alongside the diagonal 1D PDFs, while dashed gray horizontal and vertical lines mark the fiducial parameter values.}
\label{fig:nuisance-photo-bias}
\end{figure}

\begin{figure}[!htbp]
\centering
\includegraphics[width=\columnwidth]{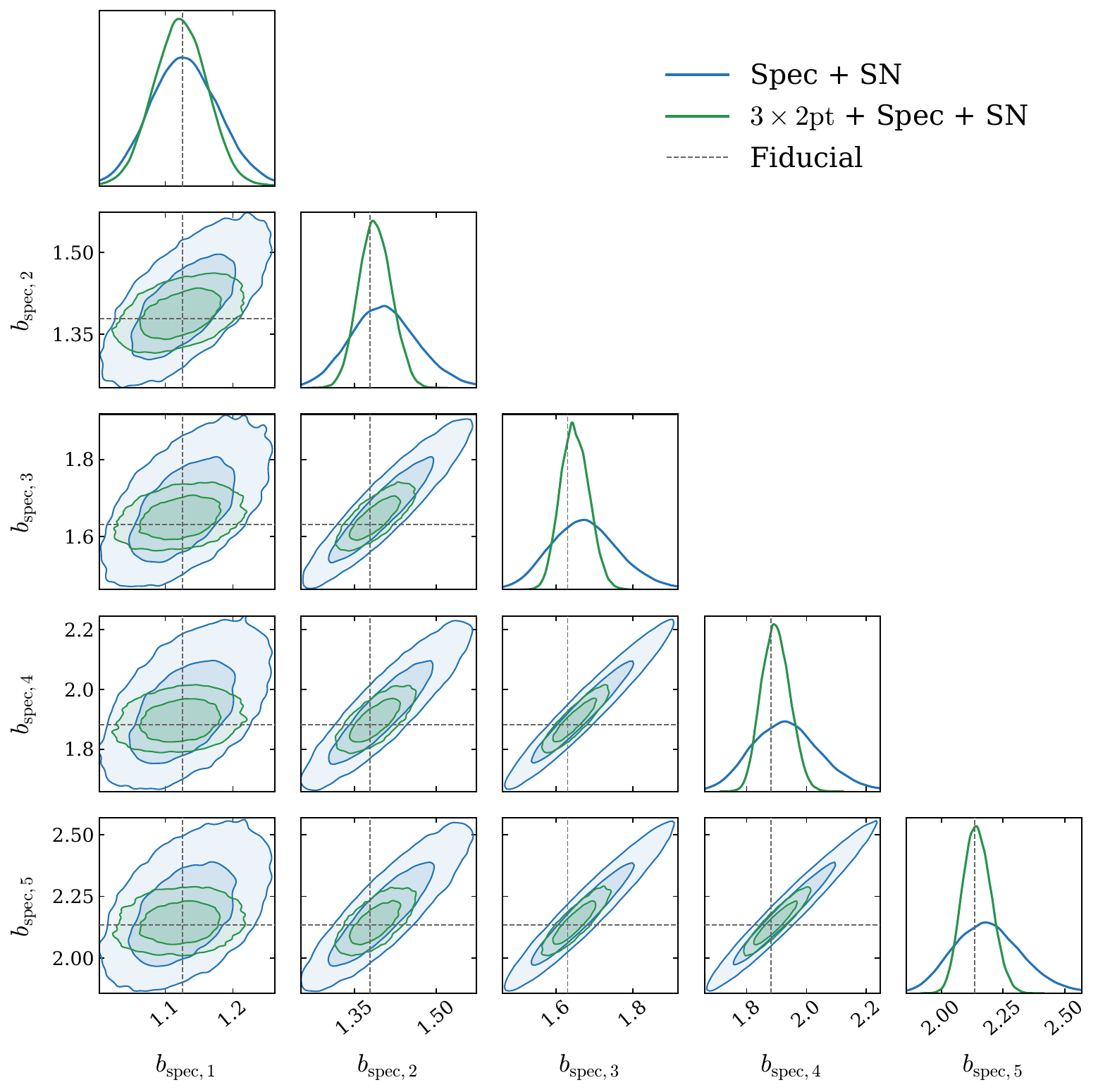}
\caption{Marginalized posterior contour plots and one-dimensional probability distribution functions (1D PDFs) of the spectroscopic galaxy bias parameters $b_{\mathrm{spec},i}$ ($i = 1, \dots, 5$) across the five spectroscopic redshift bins from CSST spectroscopic galaxy clustering combined with SNe~Ia (blue) and from the joint $3\times 2\mathrm{pt}$, spectroscopic clustering, and SNe~Ia analysis (green). Contours enclose the $1\sigma$ ($68.3\%$) and $2\sigma$ ($95.5\%$) confidence levels (CLs) alongside the diagonal 1D PDFs, while dashed gray horizontal and vertical lines mark the fiducial parameter values.}
\label{fig:nuisance-spec-bias}
\end{figure}

Figures~\ref{fig:nuisance-ia-shear}--\ref{fig:nuisance-spec-bias} present the marginalized posterior constraints on all 24 astrophysical and observational nuisance parameters summarized in Table~\ref{tab:1}.

\FloatBarrier
\bibliographystyle{JHEP}
\bibliography{biblio}

\end{document}